# Self-supervised Diffractive Representation Learning for Universal Pre-sensor Computing

*Jikai Gao,[1,2,#] Nanxing Chen,[1,2,3,4,#] Yuxiang Sun,[1,2] Shuo Wang,*[1,2,4] Jingtian Hu,*[1,2,5]*

[1]Ministry of Industry and Information Technology Key Lab of Micro-Nano Optoelectronic Information System, Harbin Institute of Technology (Shenzhen), Shenzhen 518055, Guangdong, P. R. China

[2]Guangdong Provincial Key Laboratory of Semiconductor Optoelectronic Materials and Intelligent Photonic Systems, Harbin Institute of Technology (Shenzhen), Shenzhen 518055, Guangdong, P. R. China

[3]National Key Laboratory of Laser Spatial Information, School of Astronautics, Harbin Institute of Technology, Harbin 150001, Heilongjiang, P. R. China

[4]Photonic Intelligence Ltd., Shenzhen 518055, Guangdong, P. R. China

[5]Key Laboratory of Photonic Technology for Integrated Sensing and Communication, Ministry of Education, Guangdong University of Technology, Guangzhou, 200124, Guangdong, China.

* hujingtian@hit.edu.cn, wangshuo@hit.edu.cn

[#] equal contribution

# Abstract

Diffractive networks offered a promising route towards edge intelligence by enabling fast pre-sensor optical information processing. However, these free-space optics are typically designed for a specific functionality and fixed upon fabrication while completely failing on other tasks. This paper reports a masked-autoencoder-based representation learning framework that allows diffractive networks to obtain versatile visual representations that broadly apply to general vision tasks. Without human-annotated data, this self-supervised process could develop generalizable features within diffractive optical encoders by joint optimization with an electronic decoder through a masked image-reconstruction task. Once trained, the all-optical encoder consisting with ~1.5 million parameters could serve as the universal feature extractor of target datasets across numerous vision tasks. In collaboration with lightweight electronic task heads, these fixed diffractive encoders enabled image classification at an accuracy of 68.2% for CIFAR-10 and a segmentation mIoU of 87% for Covid19RadioMSBench, closely matching the performance of the trained-from-scratch diffractive encoder while eliminating the need for re-training/reprogramming of the model weights. These results established self-supervised representation learning as a key enabler for free-space optical models towards transferable, general-purpose pre-sensor visual processors.

# 1. Introduction

Visual information is crucial for intelligent systems to perceive their surrounding environment and make decisions[1-7]. But demands of deep neural networks on computing resources became bottlenecks for deployment on edge intelligence systems such as unmanned aerial vehicles and robots[8-11]. Optical computing offers an alternative route towards edge intelligence because of its potential advantages in speed and energy efficiency[12-16]. In particular, diffractive optical networks and metasurfaces enable massively parallel, pre-sensor information processing through successive light propagation and phase modulation across multiple diffractive layers[16-27]. Because of their lack of nonlinearity[28], these free-space processors can only perform relatively simple transformations and require post-processing by digital backend models for sophisticated tasks[27,29-39]. In such hybrid optoelectronic models, however, the fact that diffractive networks and metasurfaces are typically designed and fabricated for a single task can severely limit their performance on diverse general tasks even though the electronic backend can be reprogrammed[31,40]. Therefore, the ability to extract general features that broadly apply to diverse tasks is needed for free-space diffractive computing but remains a challenge.

Self-supervised learning offers a promising approach for training frontend models that can be universally transferred across diverse tasks[41-44]. The encoder–decoder architecture commonly used in self-supervised learning is well suited to hybrid optoelectronic networks, as encoding and decoding can be naturally assigned to the optical frontend and the electronic backend, respectively[45,46,47]. Compared with other self-supervised learning methods that require challenging pre-training processes and substantial computational resources[43,48], masked autoencoder (MAE) offers a simple training objective, efficient pre-training, and the ability to capture rich spatial context through the recovery of masked image information, which allows the model to discover the underlying patterns of visual data without labels[49,50]. Although conventional MAE is built on vision transformers[51,52], which are difficult to implement in diffractive neural networks, their learning principle does not inherently depend on this architecture[53-55]. The inherent spatial wavefront processing capabilities of diffractive networks make them suitable for reconstruction tasks, which provide a basis for extending masked reconstruction-based self-supervised learning to the optical domain[50,56,57].

Here we show masked self-supervised learning of general-purpose optical encoders for pre-sensor visual computing in diverse downstream tasks. By joint training with electronic decoders through a reconstruction tasks that aims to recover images from randomly masking, the diffractive networks developed general representations of unlabeled datasets as transferable features. We demonstrated with a diffractive encoder pre-trained on CIFAR-10[58] that its collaboration with a lightweight electronic classification head achieved a 68.2% classification accuracy on the same dataset, which closely matched the performance of the same architecture (i.e. a diffractive network and a digital backend) trained completely from scratch. Similarly, a hybrid network consisting of the diffractive encoder pre-trained on medical images (MedSegBench[59]) and a segmentation head achieved mean intersection over union (mIoU) scores of 73% and 87% on the segmentation tasks for its Promise12 and Covid19Radio subsets, respectively, which were also comparable to their task-specific counterparts. These results showed that self-supervised learning completely eliminated the need for re-training and reconfiguration of diffractive processors in these vision tasks by overcoming the limited task adaptability previously imposed by supervised learning. Our work established masked self-supervised learning as a promising strategy for developing transferable representation features in pre-sensor optical models, paving the way for general-purpose optical computing in free space.

# 2. Results

## 2.1 Masked self-supervised learning framework for diffractive optical encoder

We first established the self-supervised design pipeline for diffractive networks following a MAE-based pre-training framework to facilitate universal representation learning. **Figure 1a** illustrates the architecture of a conventional digital MAE. The image was first divided into patches, each mapped to a vector through patch embedding. After masking, the vectors corresponding to the visible patches were fed into the encoder to obtain feature representations, which the decoder then used to reconstruct the masked content. **Figure 1b** shows our optical masked autoencoder (OMAE) which uses a repeated masking strategy. The framework replaced the digital MAE with a diffractive optical network and adapted the input encoding and masking operations for optical processing. In this framework, the original images were first converted into two-dimensional phase distributions by backward angular spectrum propagation to realize wavefront encoding for diffractive processing. Whereas the vision-transformer-based MAE masked the input by discarding selected patch embeddings, OMAE applied a random block mask directly to the two-dimensional phase map, removed local phase information that the decoder had to infer from the retained optical features. The masked phase maps were then encoded into complex-amplitude optical fields under uniform plane-wave illumination, allowing the remaining visual information to be processed by the diffractive optical network. To emulate masked reconstruction in digital MAE, the input mask was reapplied to the output intensity maps of the encoder recorded by the image sensor as feature maps, and a lightweight U-Net[60] decoder reconstructed the original images from the retained optical features.

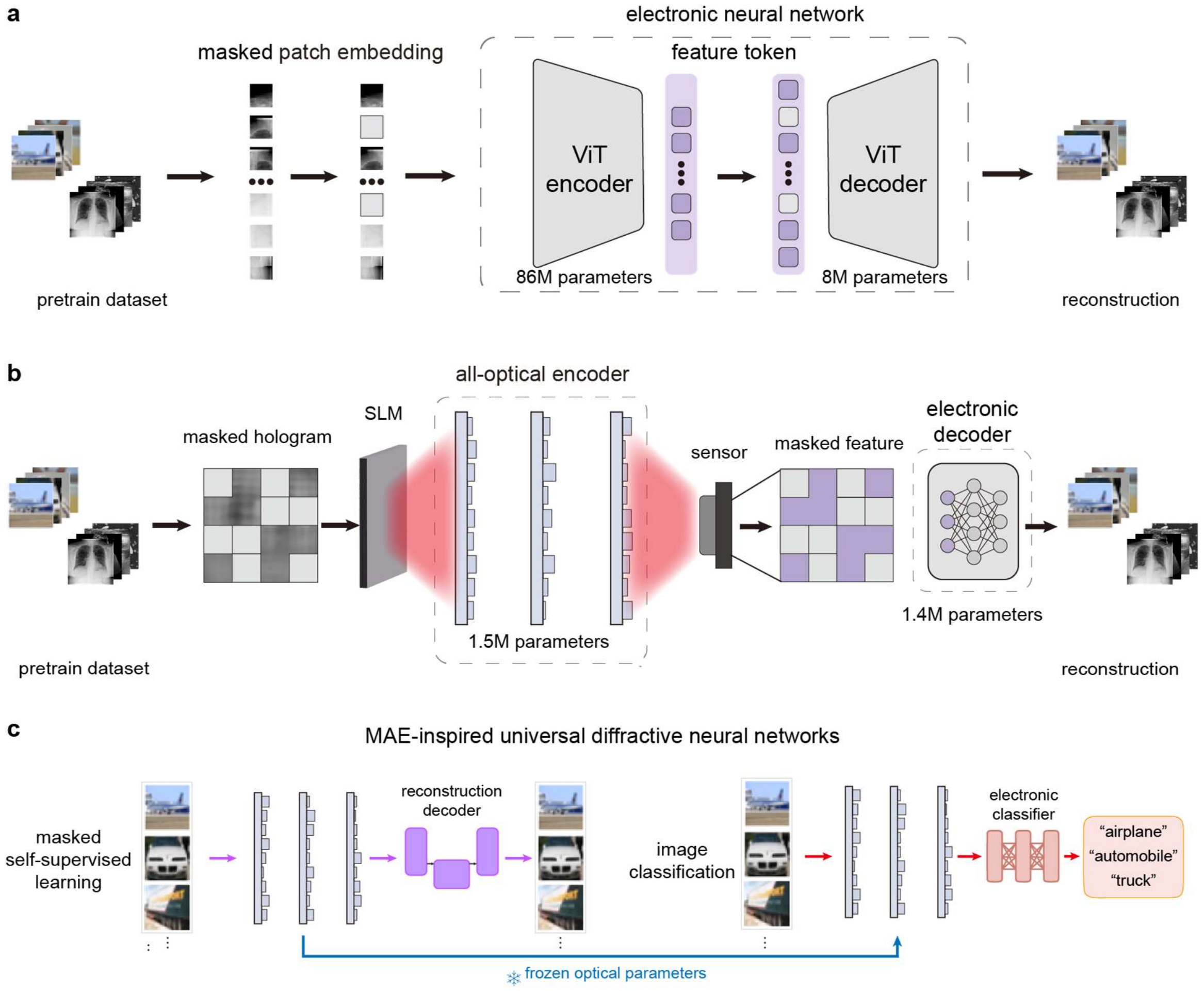

**Figure 1: Masked self-supervised pre-training and downstream adaptation.** (**a**) Conventional digital MAE architecture. (**b**) Proposed optical MAE architecture. (**c**) Downstream adaptation strategy. The parameters of the pre-trained optical encoder were frozen, and the decoder was replaced. During downstream adaptation, only the decoder was fine-tuned.

**Figure 1c** illustrates how the pre-trained OMAE is adapted to downstream vision tasks. The optical parameters were frozen after self-supervised pre-training, and the reconstruction decoder was replaced with a task-specific head such as an electronic classifier or a segmenter. Only the electronic backend was trained using task-specific labeled data, enabling the same optical encoder to support different downstream visual tasks (see **Methods** and **Supplementary Note 1** for details of the pre-training and transfer procedures).

## 2.2 Pre-training and reconstruction performance of OMAE

Through the MAE-based learning process, we pre-trained two separate designs of diffractive optical encoders (i.e., OMAE-1 and OMAE-2) to develop feature representations for the distributions of CIFAR-10 and MedSegBench, respectively (see **Supplementary Note 2** for the network architecture). **Figure 2a** shows the phase profiles of the three reflective diffractive layers after pre-training. Both encoders used the same optical configuration, diffractive processors in this study consisted of three diffractive layers where each layer consisted of $700 \times 700$ diffractive neurons with a lateral size of ~$6\lambda$ and a trainable transmission phase coefficient in the range of 0–$2\pi$. The diffractive processors operated at a wavelength of 635 nm, with an interlayer spacing of 80 mm. The distinct phase profiles were consistent with the encoders having learned different optical transformations for their respective image domains.

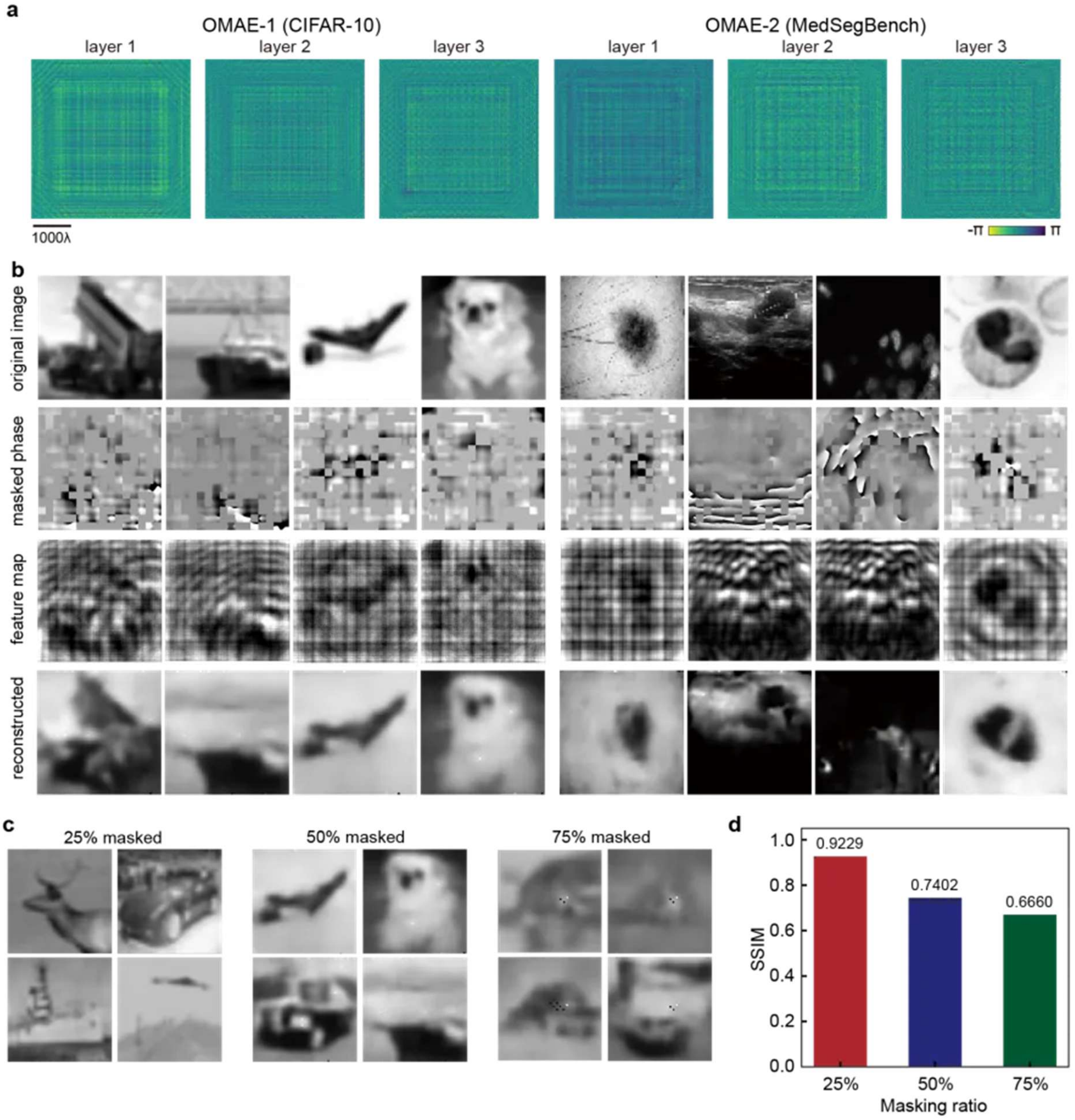

**Figure 2: Masked self-supervised pre-training and reconstruction performance of the diffractive optical encoder.** (**a**) Phase profiles of the three diffractive layers pre-trained separately on CIFAR-10 and MedSegBench. (**b**) Representative masked inputs, optical feature maps, reconstructed images, and corresponding original images from the two pre-trained networks. (**c**) Representative reconstructions at masking ratios of 25%, 50%, and 75%. (**d**) The SSIM of reconstructions at masking ratios of 25%, 50%, and 75%.

**Figure 2b** shows representative original images and their corresponding masked inputs, optically extracted feature maps, and the digitally reconstructed images. In these numerical tests, the feature maps extracted by the OMAEs were processed by the U-Net-based decoder to reconstruct the masked information of new visual data that were never used during training. Although these reconstructions lost some fine features, they clearly retrieved the majority of the contours and spatial patterns even though the input information was incomplete. We further quantified reconstruction quality using structural similarity index measure (SSIM), which assessed the degree of similarity between images as perceived by the human eye (see **Methods** for details). The two OMAEs (i.e. OMAE-1 and OMAE-2) achieved average SSIMs of 0.7402 and 0.7307 on CIFAR-10 with 10,000 test images and MedSegBench with 13,119 test images, respectively. These SSIM values suggested acceptable overall reconstruction quality where the main image contents were readily recognizable, confirming that the optical feature maps retained sufficient critical spatial information of the original image (see the **Supplementary Note 3** for additional image reconstruction results).

To further evaluate the ability of OMAEs for general feature extraction, we studied and compared the quality of image reconstructions obtained at various masking ratios (i.e. fraction of information lost), which reflected the ability of the model to infer missing contents from context. **Figure 2c** shows examples of reconstructed images over the CIFAR-10 test set based on OMAE-extracted features using encoded inputs with 25%, 50%, and 75% masking ratios. As the masking ratio increased, the reconstructed images became progressively blurrier, which was expected as more information was lost. **Figure 2d** shows the SSIM scores between the reconstructed and original images at each masking ratio. Consistent with the progressive blurring observed in **Figure 2c**, SSIM decreased as the masking ratio increased. This trend suggested that the network had greater difficulty recovering the original image content from fewer visible patches. A higher masking ratio could provide a stronger driving force for the OMAE to extract more underlying features by inferring more of the lost image information, but could also compromise feature learning if the amount of information to recover went beyond the capacity of the encoder model. Further analysis is provided in the **Supplementary Note 4**. We selected the intermediate masking ratio of 50% to pre-train the encoder for transfer to downstream tasks.

## 2.3 Transfer of OMAE representation for imaging classification

To evaluate the transferability of optical representations learned through self-supervised pre-training, we tested the application of OMAE-1 using the 10,000 images of the CIFAR-10 dataset that were never seen by the model during training. **Figure 3a** shows the architecture of OMAE-1 hybrid network adapted for image classification, along with the architectures of the two control models. We transferred OMAE-1, the optical encoder pre-trained in the previous section (as previously depicted in **Figure 2a**), directly (i.e. with frozen weights) to the image classification task, training a lightweight residual network[61] as the classification head (see the **Supplementary Note 5**). For comparison, we also trained from scratch (1) an optoelectronic model with exactly the same architecture, i.e. a 3-layer optical neural network (ONN) and a residual electronic neural network network (ENN) and (2) the stand-alone electronic residual network.

**Figure 3b** shows the confusion matrices that summarize the benchmark scores of our OMAE approach in side-by-side comparisons with the two control-group models. Despite minor differences in class-wise error patterns, the hybrid optical–electronic network using the general features from OMAE-1 achieved a test accuracy closely comparable to that of the model jointly trained from scratch in a task-specific manner while surpassing the purely electronic residual network baseline. **Figure 3c** shows how the classification accuracy of the OMAE hybrid model and the two control models changed over 100 training epochs. In the later epochs, classification accuracy stabilized at similar levels for the OMAE hybrid model and the hybrid model jointly trained from scratch. The purely electronic residual network improved rapidly in the early epochs, but its accuracy subsequently fluctuated around a lower level. These results indicated that the hybrid networks, including the model adapted from OMAE-1, trained more stably and converged more readily than the purely electronic baseline.

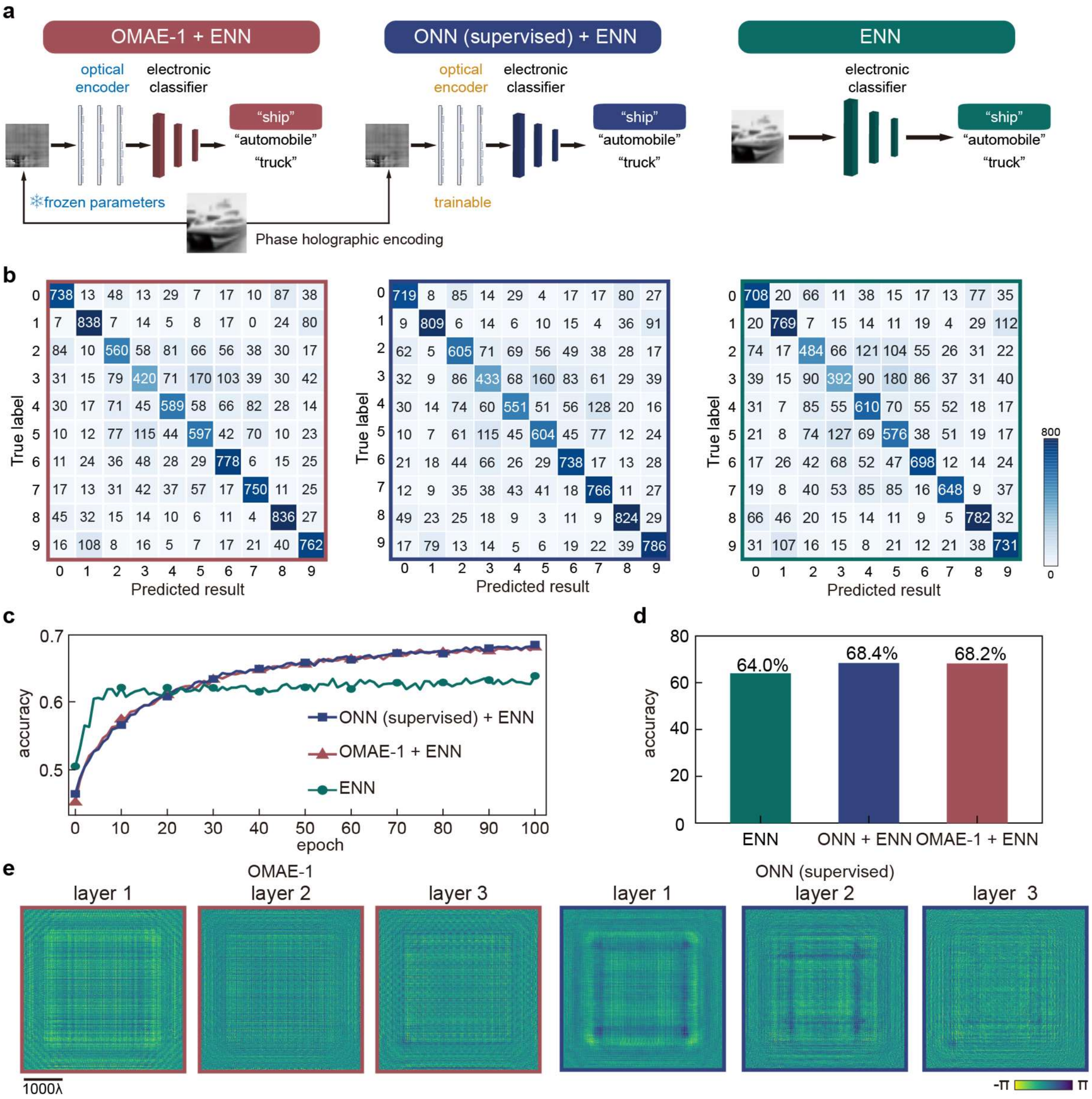

**Figure 3: Classification transfer performance of the pre-trained diffractive optical encoder.** (**a**) Comparison of the architectures and training strategies of three classification models. (**b**) Normalized confusion matrices of the three models on the CIFAR-10 test set. (**c**) Classification accuracy of the three models over 100 training epochs on CIFAR-10. (**d**) Comparison of the final classification accuracies of the three models. (**e**) Phase profiles of the three diffractive layers obtained through MAE self-supervised pre-training and supervised classification training.

**Figure 3d** shows the final classification accuracies of the three models. The OMAE hybrid optical–electronic network achieved 68.2% accuracy, 4.2% above the purely electronic residual network baseline (64.0%) and just 0.2% below the hybrid model jointly trained from scratch (68.4%). These results further demonstrated that OMAE pre-training yielded optical representations that were transferable to a different task.

**Figure 3e** compares the phase profiles of the three diffractive layers obtained through OMAE pre-training and supervised classification training. Both approaches yielded spatially structured phase profiles, with distinct local patterns. This difference was consistent with the two training objectives, but the OMAE model achieved a classification accuracy within 0.2% of the task-specific model, suggesting that its optical features transferred effectively to other downstream tasks. We hypothesize that MAE pre-training enabled the diffractive network to learn more generalizable phase profiles and thereby extract more fundamental visual features (see the **Supplementary Note 6** for a further validation).

## 2.4 Transfer of OMAE representation for image segmentation

To test whether a fixed optical encoder could also support pixel-level segmentation, another key task in visual computing, we selected two subsets of MedSegBench (i.e. the prostate segmentation dataset Promise12MSBench and the COVID-19 lung segmentation dataset

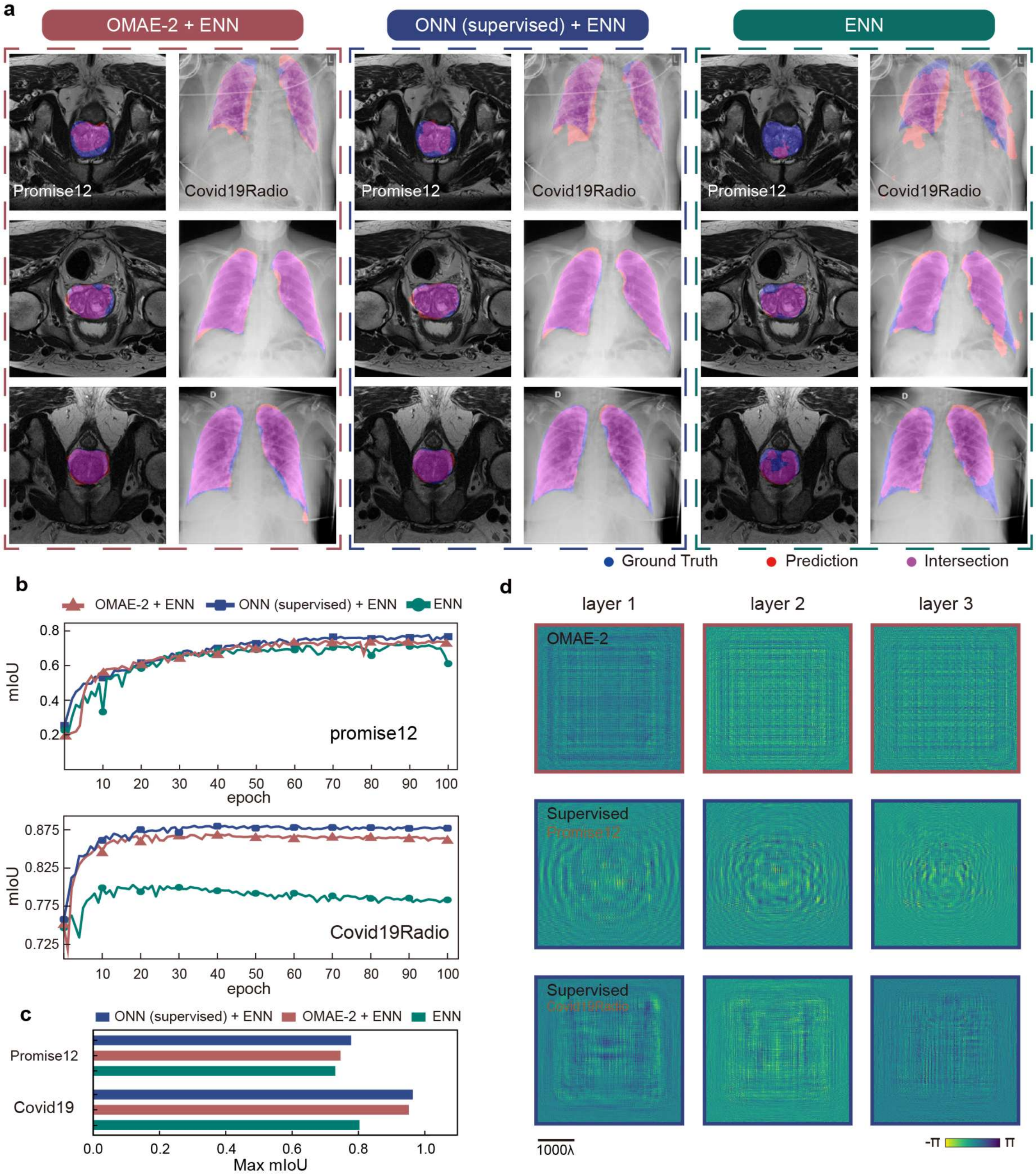

**Figure 4: Image segmentation transfer performance of the pre-trained diffractive optical encoder.** (**a**) Representative segmentation results of the hybrid network based on OMAE-2, hybrid network based on supervised ONN, and ENN. (**b**) Mean intersection over union (mIoU) of the three models over training epochs. (**c**) Comparison of the maximum mIoU achieved by the three models on both subsets. (**d**) Phase profiles of the three diffractive layers in the pre-trained optical encoder and the encoders trained under supervision for each segmentation task.

Covid19RadioMSBench) for downstream evaluation. Both tasks used OMAE-2, the optical encoder pre-trained on the composite MedSegBench dataset, as the encoder for their downstream networks and included the same control groups as in Section 2.3 (see the **Supplementary Note 7** for the network architecture).

**Figure 4a** compares the predicted masks with manual annotations for representative samples. We took the difference between each predicted mask and its corresponding manual annotation for 295 prostate MR images and 4,236 chest radiographs (see **Methods**). In these examples, the masks produced by the OMAE-2 hybrid model captured most of the annotated prostate and closely followed the boundaries of both lungs, with contours similar to those of the hybrid model jointly trained from scratch. The purely electronic baseline missed a larger portion of the prostate and extended its predictions beyond the annotated boundaries at the lung bases. These results indicated that the OMAE-2 hybrid model achieved segmentation accuracy comparable to that of the jointly trained models and higher than that of the purely electronic baseline.

**Figure 4b** compares the mIoU of the OMAE-2 hybrid model and the two control models over 100 training epochs for each of the two segmentation tasks. The mIoU curves followed similar trends on both segmentation subsets. In the later epochs, the OMAE-2 hybrid model reached an mIoU close to that of the jointly trained hybrid model, and both maintained higher and more stable mIoU scores than the purely electronic baseline. As in classification, this pattern suggests that the hybrid architecture supported more stable convergence during segmentation training and that OMAE-2 retained this advantage with its optical encoder frozen. **Figure 4c** compares the peak mIoU values. The model with OMAE-2 reached approximately 75% on Promise12MSBench and 87% on Covid19RadioMSBench, compared with 77% and 88% for the jointly trained hybrid models and 73% and 80% for the electronic baselines. With the same fixed optical encoder, the OMAE-2 hybrid model outperformed the purely electronic residual network in mIoU on both segmentation tasks and approached the performance of the task-specific hybrid models jointly trained from scratch. Together, these results highlighted the adaptability of OMAE-2 across image structure, also demonstrating the ability of the OMAE framework to transfer across downstream tasks and dataset subsets.

**Figure 4d** further presents the phase profiles of the three layers in the pre-trained optical encoder and in the encoders trained under supervision for each segmentation task. We found that the phase modulation patterns in the supervised encoders were concentrated mainly in regions corresponding to the segmentation targets, whereas those in OMAE-2 resembled the patterns observed in OMAE-1. Together with the mIoU results on both segmentation datasets, these observations provided further evidence that MAE pre-training enabled diffractive networks to learn more generalizable phase profiles (see the **Supplementary Note 6** for a detailed quantitative analysis).

## Discussion

This study presents a diffractive optical representation learning framework based on masked self-supervised learning, enabling a pre-trained optical encoder with fixed parameters to support classification and segmentation by replacing and training the electronic backend. This training strategy provides a route to reducing the coupling between fixed optical devices and specific tasks, allowing adaptation to different tasks primarily through adjustments to the electronic backend. On CIFAR-10 classification and two medical image segmentation tasks, the framework achieves performance close to that of task-specific joint training. Future work could map the pre-trained phase distributions onto fabricable diffractive surfaces or metasurface structures, incorporating fabrication constraints and device-error-aware training to physically realize the fixed optical encoder. Compact optical designs could further integrate the encoder with an image sensor and a lightweight electronic backend, providing a foundation for universal hybrid optical–electronic vision systems.

# METHODS

## Overview of OMAE pre-training and downstream adaptation

The OMAE workflow consisted of masked self-supervised pre-training followed by supervised adaptation to downstream tasks. The diffractive encoder OMAE-1 was pre-trained on CIFAR-10 using masked image reconstruction. OMAE-2 was independently pre-trained on the composite MedSegBench dataset using the same procedure. During pre-training, each image was converted into a phase hologram through a simulated wave propagation modeled by the angular spectrum method. Then, the phase profile of this wavefront was masked by randomly setting a fraction of patches/blocks to zero. The masked phase map was then encoded onto a plane wave by modulating its phase according to the masked phase distribution while maintaining a uniform amplitude. As the resulting optical field propagated through the diffractive encoder to be pre-trained, its phase was successively modulated by the three trainable diffractive layers. Output intensity was recorded at the sensor plane, and the same block mask was reapplied to the intensity map recorded at the sensor plane, and the retained optical features were passed to an electronic U-Net to reconstruct the original image. The network parameters were optimized by minimizing the reconstruction loss between the original and reconstructed images. This loss combined mean squared error and SSIM loss and was calculated over the entire image. The loss gradients were backpropagated through the electronic decoder, intensity detection and differentiable optical propagation model to jointly update the phase parameters of the three diffractive layers and the weights of the electronic decoder.

For downstream adaptation, we froze the pre-trained encoder, supplied unmasked phase inputs, and replaced the U-Net with a task-specific electronic head. For classification, we paired OMAE-1 with a classification head trained on CIFAR-10 class labels. For segmentation, we paired the same frozen OMAE-2 encoder with two separate segmentation heads, one trained on prostate masks from Promise12MSBench and the other on lung masks from Covid19RadioMSBench. In each downstream task, only the electronic head was trained. The following subsections describe the optical propagation model, masking strategy, phase encoding, and parameter optimization methods in detail.

## Forward-propagation model of the diffractive optical encoder

The optical encoder consisted of three reflective phase-modulating diffractive layers and operated at a wavelength of 635 nm. The input image was encoded as a two-dimensional phase distribution imposed on a uniform plane wave. The initial optical field amplitude was normalized to 1, and its complex amplitude was expressed as:

$$U_{in}(x, y) = \exp[\mathrm{i}\phi_{in}(x, y)] \tag{1}$$

Here, $x$ and $y$ denoted the transverse spatial coordinates, and $\phi_{in}(x,y)$ was the input phase distribution carrying the image information. The input resolution was 512 × 512 pixels. The input field was zero-padded to a computational grid of 700 × 700 and subjected to an input shift correction, yielding the complex optical field $\mathrm{U}_0$ that entered the propagation model.

Forward propagation through the network comprised alternating free-space diffraction and local phase modulation by the diffractive layers. The propagation distances from the input plane to the first diffractive layer, between adjacent diffractive layers, and from the third diffractive layer to the detection plane were all 80 mm. The optical field after modulation by the $l^{\text{th}}$ layer was given by:

$$U_l(x, y) = \exp[i\theta_l(x, y)]\, \mathcal{P}_z\{U_{l-1}(x, y)\}, \qquad l = 1, 2, 3 \tag{2}$$

Here, $z$ = 80 mm, and $\theta_l$ denoted the phase modulation distribution of the $l^{\text{th}}$ layer. After modulation by the third layer, the optical field propagated to the detection plane:

$$U_{\mathrm{det}}(x,y) = \mathcal{P}_z\{U_3(x,y)\} \tag{3}$$

The complete optical encoding process therefore comprised four free-space propagation steps and three phase modulation steps. Within the active modulation region, each diffractive layer had a unit-modulus complex modulation coefficient and modified only the phase of the incident optical field. Free-space propagation was calculated using the off-axis angular spectrum method, with the single-step propagation operator expressed as:

$$\mathcal{P}_z\{U\} = \mathcal{F}^{-1}[\, H_z \, \mathcal{F}\{U\}] \tag{4}$$

Here, $\mathcal{F}$ and its inverse denoted the two-dimensional Fourier transform and inverse Fourier transform, respectively. $H_z$ was the propagation transfer function:

$$H(f_x, f_y; z; a, b) = \begin{cases} 0, & {f_x}^2 + {f_y}^2 > \dfrac{1}{\lambda^2} \\ \exp[i2\pi(z\sqrt{\dfrac{1}{\lambda^2} - f_x^2 - f_y^2} + f_x a + f_y b)], & {f_x}^2 + {f_y}^2 \leq \dfrac{1}{\lambda^2} \end{cases} \tag{5}$$

Here, $\lambda$ was the illumination wavelength, and $f_x$ and $f_y$ were the spatial frequencies in the transverse $x$–$y$ plane, perpendicular to the propagation direction. The parameters $a$ and $b$ denoted the translational displacements between successive layers along the $x$ and $y$ directions, respectively.

## Random block masking strategy

During pre-training, random block masking was applied to partially obscure the input information. An input image of size $H \times W$ was divided into non-overlapping patches of size $p \times p$, where both H and W were divisible by $p$. The total number of patches was:

$$N = \frac{H}{p} \times \frac{W}{p} \tag{6}$$

Given a masking ratio r, the number of masked patches in each sample was:

$$N_{\text{mask}} = \lfloor rN \rfloor \tag{7}$$

For each sample in a batch, an independent random permutation of all patch indices was generated, and the first $N_{\text{mask}}$ indices were selected as masked locations, implementing random sampling without replacement. The patch-level mask was then expanded to the original image resolution by repeating each entry p times along both spatial dimensions. All channels within a sample shared the same spatial mask, while masks were generated independently for different samples.

A binary retention mask was defined as:

$$M(x,y) = \begin{cases} 0, & \text{masked,} \\ 1, & \text{retained.} \end{cases} \tag{8}$$

The masking operation is expressed as:

$$\widetilde{X} = M \odot X \tag{9}$$

Here, $X$ denoted the input, $\widetilde{X}$ was the masked result, and $\odot$ denoted element-wise multiplication. In the implementation, a Boolean tensor identified the masked locations, and the corresponding elements were directly set to zero, which was equivalent to multiplication by the binary mask. New masked locations were randomly selected each time the mask-generation function was called. The resulting phase-encoded input field was expressed as:

$$\underset{\text{in}}{\widetilde{U}}(x,y) = \exp[iM(x,y)\phi_{\text{in}}(x,y)] \tag{10}$$

The optical field amplitude in the masked regions therefore remained 1, but these regions no longer carried their original local phase modulation information. In this study, the patch size was $32 \times 32$ pixels, and the masking ratio was 0.5. For a $512 \times 512$ input, this yielded 256 patches, of which 128 were randomly masked in each sample.

## Phase holographic encoding of input images

To convert dataset images into phase inputs for the diffractive optical encoder, we used a phase holographic encoding method based on backward angular spectrum propagation. Each $512 \times 512$ image was first treated as the optical field amplitude at the target plane, with its initial phase set to zero, yielding the target complex field:

$$U_{\text{tar}}(x, y) = A_{\text{img}}(x, y) \exp(i\phi_0) = A_{\text{img}}(x, y) \tag{11}$$

Here, $A_{\text{img}}$ denoted the grayscale values of the input image, $\phi_0$ denoted the initial phase profile, which was set to zero at all spatial positions. The target optical field was then back-propagated to the input plane over the total propagation distance of the optical encoder. This distance comprised the distance from the input plane to the first diffractive layer, the two interlayer distances, and the distance from the final layer to the detection plane:

$$D = z_{\text{in}} + 2z_{\text{layer}} + z_{\text{out}} = 320\,\text{mm} \tag{12}$$

The phase input was calculated using angular spectrum propagation. First, the target complex field was centrally zero-padded to $1024 \times 1024$ to reduce periodic wraparound effects caused by the finite computational window. The backward propagation transfer function was then applied in the spatial frequency domain, and the propagated field was centrally cropped back to $512 \times 512$:

$$U_{\text{back}} = C_{512 \times 512}\{\mathcal{F}^{-1}[\mathcal{F}\{Z_{1024 \times 1024}(U_{\text{tar}})\}H_{-D}]\} \tag{13}$$

Here, $Z$ denoted central zero-padding, $C$ denotes central cropping, and $\mathcal{F}$ and its inverse denoted the two-dimensional Fourier transform and inverse Fourier transform, respectively. The backward propagation transfer function was expressed as:

$$H_{\text{back}}(f_x, f_y; D) = \begin{cases} 0, & f_x^2 + f_y^2 > \dfrac{1}{\lambda^2}, \\ \exp\left[-i\,2\pi D \sqrt{\dfrac{1}{\lambda^2} - f_x^2 - f_y^2}\,\right], & f_x^2 + f_y^2 \leq \dfrac{1}{\lambda^2}. \end{cases} \tag{14}$$

Here, $f_x$ and $f_y$ were the spatial frequencies associated with the sampling intervals. Finally, the phase of the back-propagated complex field was extracted to obtain the input phase hologram:

$$\phi_{\text{in}}(x, y) = \arg[U_{\text{back}}(x, y)] \tag{15}$$

## Parameter optimization methods for MAE pre-training and downstream task fine-tuning

We adopted a two-stage training strategy comprising self-supervised pre-training and downstream task adaptation. During pre-training, two independent hybrid optical–electronic networks were trained on CIFAR-10 and the MedSegBench composite medical dataset, respectively. Complete original images served as reconstruction targets, while the corresponding masked phase maps were used as inputs, without requiring class labels or pixel-level annotations. A lightweight U-Net with approximately 1.4 million parameters served as the electronic backend. The pre-training objective combined mean squared error (MSE) and SSIM loss to constrain pixel-wise reconstruction errors and local structural differences:

$$\mathcal{L}_{\text{pre}} = \alpha\,\text{MSE}(X, \hat{X}) + \beta[1 - \text{SSIM}(X, \hat{X})] \tag{16}$$

Here, $X$ and $\hat{X}$ denoted the original and reconstructed images, respectively, and $\alpha$ and $\beta$ were loss weights, with $\alpha/\beta = 5$. The reconstruction loss was calculated over the entire image, enabling the network to recover information in both visible and masked regions. Gradients were backpropagated through the electronic decoder, intensity detection, and differentiable optical propagation model to jointly update the phase parameters of the three diffractive layers and the U-Net weights.

During downstream adaptation, all phase parameters of the pre-trained optical encoder were frozen, and the reconstruction decoder was replaced with a task-specific electronic backend. For classification, phase maps generated from CIFAR-10 images were used as inputs. The CIFAR-pre-trained optical encoder was connected to a lightweight residual classification head with approximately 2 million parameters, which was trained using class labels. Classification was optimized using cross-entropy loss:

$$\mathcal{L}_{\text{cls}} = -\frac{1}{B}\sum_{n=1}^{B}\sum_{k=1}^{K} y_{n,k} \log p_{n,k} \tag{17}$$

Here, $B$ was the batch size, $K = 10$ was the number of classes, $y$ denoted the one-hot encoded labels, and $p$ denoted the class probabilities predicted by the classifier.

For segmentation, the inputs were phase maps generated from the Promise12MSBench and Covid19RadioMSBench subsets of MedSegBench. Both tasks shared the same MedSegBench pre-trained optical parameters. The pre-trained optical encoder was connected to a lightweight residual segmentation head with approximately 2 million parameters, and a separate electronic head was fine-tuned for each task using pixel-level annotations. Only the electronic backend parameters were updated during downstream training, while the optical encoder remained fixed.

For binary foreground–background segmentation, the training objective combined binary cross-entropy (BCE) and Dice losses. BCE penalized pixel-wise classification errors, whereas Dice loss constrained the overlap between predicted regions and ground-truth annotations. Their weights were set to 0.4 and 0.6, respectively:

$$\mathcal{L}_{\text{seg}} = 0.4\,\mathcal{L}_{\text{BCE}} + 0.6\,\mathcal{L}_{\text{Dice}} \tag{18}$$

The BCE loss was defined as:

$$\mathscr{L}_{\mathrm{BCE}} = -\frac{1}{BN_{\mathrm{pix}}}\sum_{\mathrm{n=1}}^{B}\sum_{\mathrm{j=1}}^{N_{\mathrm{pix}}}\left[Y_{n,j}\, log\, P_{n,j} + \left(1 - Y_{n,j}\right)\log\left(1 - P_{n,j}\right)\right] \tag{19}$$

And the Dice loss was defined as:

$$\mathcal{L}_{\mathrm{Dice}} = \frac{1}{B}\sum_{n=1}^{B}\left[1 - \frac{2\sum_{j=1}^{N_{\mathrm{pix}}} P_{n,j}\, Y_{n,j} + \varepsilon}{\sum_{j=1}^{N_{\mathrm{pix}}} P_{n,j} + \sum_{j=1}^{N_{\mathrm{pix}}} Y_{n,j} + \varepsilon}\right] \tag{20}$$

Here, $B$ is the batch size, $N_{\mathrm{pix}}$ is the number of pixels per image, $\mathrm{Y}$ denoted the binary segmentation annotations, $P$ denoted the predicted foreground probabilities, and $\varepsilon$ was a smoothing constant for numerical stability.

Both pre-training and downstream training used the Adamax optimizer with a learning rate of $1 \times 10^{-4}$, a batch size of 10, and 100 epochs per stage. All training was performed on an NVIDIA GeForce RTX 5070 GPU, and final performance was evaluated on independent test sets.

## Datasets and data partitioning

Two datasets, CIFAR-10 and MedSegBench, were used for self-supervised pre-training and downstream task evaluation. CIFAR-10 consisted of 60,000 color images distributed equally across 10 classes. Following the official data partition, 50,000 images were used for training and 10,000 images were reserved for testing. The images were converted to grayscale before phase encoding in this study. MedSegBench consisted of 35 medical image segmentation datasets covering diverse imaging modalities and anatomical structures. The composite dataset contained 66,165 images, including 45,666 training images, 7,380 validation images and 13,119 test images.

OMAE-1 and OMAE-2 were pre-trained on the training sets of CIFAR-10 and the composite MedSegBench dataset, respectively. For downstream classification, the CIFAR-10 training set and its corresponding labels were used to fine-tune the OMAE-1 hybrid network and train the control models, and the test set was used to evaluate their classification performance. For downstream segmentation, the training images and corresponding segmentation masks from two subsets of MedSegBench, Promise12 and Covid19Radio, were used to fine-tune the OMAE-2 hybrid network and train the control models. The corresponding test sets were used to evaluate their segmentation performance. Promise12 contained 1,473 images, including 1,031 training, 147 validation and 295 test images. Covid19Radio contained 21,165 images, including 14,814 training, 2,115 validation and 4,236 test images.

# DECLARATIONS

## Availability of data and materials

The data that support the findings of this study are available from the corresponding author upon reasonable request.

## Competing interests

The authors declare no competing financial interest.

## Funding

This research was supported by the Guangdong Major Project of Basic Research (2025B0303000008); National Natural Science Foundation of China (No. 62535008; grant no. 62405076); the Guangdong Provincial Key Laboratory of Semiconductor Optoelectronic Materials and Intelligent Photonic Systems (no. 2023B1212010003); the Guangdong Provincial Quantum Science Strategic Initiative (no. GDZX2306002); the Shenzhen Science and Technology Program (JCYJ20240813104929039, JCYJ20250604145557075); the Guangdong Basic and Applied Basic Research Foundation (no. 2025A1515011713). J.H. was also supported by the research funding of Key Laboratory of Photonic Technology for Integrated Sensing and Communication, Ministry of Education, Guangdong University of Technology, Guangzhou.

## Authors’ contributions

J.H., N.C. and S.W. conceived the initial idea. J.G. performed the design and training of the model assisted by N.C., S.W., Y.S. J.G., N.C., J.H., and S.W. worked on the analysis of the resulting models. J.G., N.C., and Y.S. conducted the experimental imaging test. All the authors contributed to the preparation of the manuscript. J.H. supervised the research.

## Authors’ information

Jikai Gao and Nanxing Chen contributed equally to this work.

Corresponding Author:

*Phone: +86-13923757674. E-mail: hujingtian@hit.edu.cn. (J. Hu)

ORCID:

Jikai Gao: 0009-0005-9309-9912

Nanxing Chen: 0009-0009-2667-5421

Yuxiang Sun: 0009-0009-5516-8453

Shuo Wang: 0000-0003-4058-6897

Jingtian Hu: 0000-0002-0528-6250

# REFERENCES

1 Nern, A. *et al.* Connectome-driven neural inventory of a complete visual system. *Nature* **641**, 1225-1237, doi:10.1038/s41586-025-08746-0 (2025).

2 Ko, B. C. A Brief Review of Facial Emotion Recognition Based on Visual Information. **18**, 401 (2018).

3 Chowdhury, S. & Soni, B. ENVQA: Improving Visual Question Answering model by enriching the visual feature. *Engineering Applications of Artificial Intelligence* **142**, 109948, doi:https://doi.org/10.1016/j.engappai.2024.109948 (2025).

4 in *2018 IEEE 3rd International Conference on Image, Vision and Computing (ICIVC).* 1-1.

5 Li, L. J., Socher, R. & Fei-Fei, L. in *2009 IEEE Conference on Computer Vision and Pattern Recognition.* 2036-2043.

6 Lu, S. *et al.* General lightweight framework for vision foundation model supporting multi-task and multi-center medical image analysis. *Nature Communications* **16**, 2097, doi:10.1038/s41467-025-57427-z (2025).

7 Grigorescu, S., Trasnea, B., Cocias, T. & Macesanu, G. A survey of deep learning techniques for autonomous driving. **37**, 362-386, doi:https://doi.org/10.1002/rob.21918 (2020).

8 Shanahan, M., McDonell, K. & Reynolds, L. Role play with large language models. *Nature* **623**, 493-498, doi:10.1038/s41586-023-06647-8 (2023).

9 Sze, V., Chen, Y. H., Yang, T. J. & Emer, J. S. Efficient Processing of Deep Neural Networks: A Tutorial and Survey. *Proceedings of the IEEE* **105**, 2295-2329, doi:10.1109/JPROC.2017.2761740 (2017).

10 Strubell, E., Ganesh, A. & McCallum, A. 3645-3650 (Association for Computational Linguistics).

11 Wang, C. Y., Bochkovskiy, A. & Liao, H. Y. M. in *2023 IEEE/CVF Conference on Computer Vision and Pattern Recognition (CVPR).* 7464-7475.

12 McMahon, P. L. J. N. R. P. The physics of optical computing. **5**, 717-734 (2023).

13 Shen, Y. *et al.* Deep learning with coherent nanophotonic circuits. **11**, 441-446 (2017).

14 Xu, X. *et al.* 11 TOPS photonic convolutional accelerator for optical neural networks. **589**, 44-51 (2021).

15 Feldmann, J. *et al.* Parallel convolutional processing using an integrated photonic tensor core. **589**, 52-58 (2021).

16 Fu, T. *et al.* Optical neural networks: progress and challenges. **13**, 263 (2024).

17 Lin, X. *et al.* All-optical machine learning using diffractive deep neural networks. **361**, 1004-1008 (2018).

18 Hu, J. *et al.* Diffractive optical computing in free space. **15**, 1525 (2024).

19 Xu, D., Ma, Y., Jin, G. & Cao, L. J. E. Intelligent photonics: a disruptive technology to shape the present and redefine the future. **46**, 186-213 (2025).

20 Wu, N. *et al.* Intelligent nanophotonics: when machine learning sheds light. **5**, 5 (2025).

21 Hu, J. *et al.* Subwavelength imaging using a solid-immersion diffractive optical processor. *eLight* **4**, 8, doi:10.1186/s43593-024-00067-5 (2024).

22 Dong, Y., Bai, Y., Zhang, Q., Luan, H. & Gu, M. High-throughput optical neuromorphic graphic processing at millions of images per second. *eLight* **5**, 29, doi:10.1186/s43593-025-00106-9 (2025).

23 Sun, Y. *et al.* All-Optical Diffractive Operators for Rapid, Computer-Free Morphological Transformations. **15**, e70031, doi:10.1002/nap2.70031 (2026).

24 Wang, F. *et al.* Diffractive Arithmetic Processing by Conditional Optical Generative Models. **20**, e02983, doi:https://doi.org/10.1002/lpor.202502983 (2026).

25 Han, J. *et al.* Dispersive folded metasurfaces for visible light communications beyond 1 Tbps. *eLight* **6**, 30, doi:10.1186/s43593-026-00146-9 (2026).

26 Cui, X. *et al.* Metasurfaces for Edge Detection and Spatial Differentiation in Free Space. **36**, e74788, doi:https://doi.org/10.1002/adfm.74788 (2026).

27 Dong, Y. *et al.* Metasurface accelerated neural networks for gaze estimation in AR and VR. (2026).

28 Dong, Y. *et al.* Scalable multilayer diffractive neural network with all-optical nonlinear activation. *PhotoniX Synergy* **1**, 26, doi:10.1007/s44519-026-00026-2 (2026).

29 Mengu, D., Luo, Y., Rivenson, Y. & Ozcan, A. J. I. J. o. S. T. i. Q. E. Analysis of diffractive optical neural networks and their integration with electronic neural networks. **26**, 1-14 (2019).

30 Chang, J., Sitzmann, V., Dun, X., Heidrich, W. & Wetzstein, G. J. S. r. Hybrid optical-electronic convolutional neural networks with optimized diffractive optics for image classification. **8**, 12324 (2018).

31 Qu, G. *et al.* All-dielectric metasurface empowered optical-electronic hybrid neural networks. **16**, 2100732 (2022).

32 Zheng, H. *et al.* Meta-optic accelerators for object classifiers. **8**, eabo6410 (2022).

33 Xiang, J., Colburn, S., Majumdar, A. & Shlizerman, E. J. A. O. Knowledge distillation circumvents nonlinearity for optical convolutional neural networks. **61**, 2173-2183 (2022).

34 Choi, M. *et al.* Transferable polychromatic optical encoder for neural networks. *Nature Communications* **16**, 5623, doi:10.1038/s41467-025-61338-4 (2025).

35 Luo, M. *et al.* Highly scalable machine vision enabled with meta-optics-based ultra-wide neural network. *eLight* **6**, 10, doi:10.1186/s43593-026-00127-y (2026).

36 Peng, J. *et al.* Optical metasurfaces for general vision processing on the edge. *Nature* **654**, 917-925, doi:10.1038/s41586-026-10635-z (2026).

37 Ghapandar Kashani, P., Chen, S. & Ozcan, A. Scalable, energy-efficient optical-neural architecture for multiplexed deepfake video detection. *eLight* **6**, 27, doi:10.1186/s43593-026-00143-y (2026).

38 Wei, K. *et al.* Spatially varying nanophotonic neural networks. **10**, eadp0391, doi:doi:10.1126/sciadv.adp0391 (2024).

39 Fu, W. *et al.* All-Optical Meta-Convolutional Neural Networks for Reconfigurable Image Identification. e72206 (2026).

40 Zheng, H. *et al.* Multichannel meta-imagers for accelerating machine vision. *Nature Nanotechnology* **19**, 471-478, doi:10.1038/s41565-023-01557-2 (2024).

41 Doersch, C., Gupta, A. & Efros, A. A. in *Proceedings of the IEEE international conference on computer vision.* 1422-1430.

42 Pathak, D., Krahenbuhl, P., Donahue, J., Darrell, T. & Efros, A. A. in *Proceedings of the IEEE conference on computer vision and pattern recognition.* 2536-2544.

43 Chen, T., Kornblith, S., Norouzi, M. & Hinton, G. in *International conference on machine learning.* 1597-1607 (PmLR).

44 Caron, M. *et al.* in *2021 IEEE/CVF international conference on computer vision (ICCV).* 9630-9640 (IEEE).

45 Metzler, C. A., Ikoma, H., Peng, Y. & Wetzstein, G. in *2020 IEEE/CVF Conference on Computer Vision and Pattern Recognition (CVPR).* 1372-1382.

46 Wu, S.-H., Latifi, S. M., Lin, C.-W. & Yang, S.-H. J. A. P. Terahertz compressive optical–digital neural network imaging. **10** (2025).

47 Kim, M., Kim, Y. & Park, W. I. Image processing with Optical matrix vector multipliers implemented for encoding and decoding tasks. *Light: Science & Applications* **14**, 248, doi:10.1038/s41377-025-01904-z (2025).

48 Chen, X., Xie, S. & He, K. in *2021 IEEE/CVF international conference on computer vision (ICCV).* 9620-9629 (IEEE).

49 He, K. *et al.* in *2022 IEEE/CVF conference on computer vision and pattern recognition (CVPR).* 15979-15988 (IEEE).

50 Feichtenhofer, C., Li, Y. & He, K. J. A. i. n. i. p. s. Masked autoencoders as spatiotemporal learners. **35**, 35946-35958 (2022).

51 Dosovitskiy, A. J. a. p. a. An image is worth 16x16 words: Transformers for image recognition at scale. (2020).

52 Vaswani, A. *et al.* in *Nips.* 6000-6010.

53 Tong, Z., Song, Y., Wang, J. & Wang, L. J. A. i. n. i. p. s. Videomae: Masked autoencoders are data-efficient learners for self-supervised video pre-training. **35**, 10078-10093 (2022).

54 Li, Y., Mao, H., Girshick, R. & He, K. in *European conference on computer vision.* 280-296 (Springer).

55 Woo, S. *et al.* in *2023 IEEE/CVF Conference on Computer Vision and Pattern Recognition (CVPR).* 16133-16142 (Ieee).

56 Işıl, Ç. *et al.* All-optical image denoising using a diffractive visual processor. **13**, 43 (2024).

57 Lv, X. *et al.* Pre-training Enables Extraordinary All-optical Image Denoising. (2026).

58 Krizhevsky, A. & Hinton, G. Learning multiple layers of features from tiny images. (2009).

59 Kuş, Z. & Aydin, M. J. S. D. MedSegBench: A comprehensive benchmark for medical image segmentation in diverse data modalities. **11**, 1283 (2024).

60 Ronneberger, O., Fischer, P. & Brox, T. in *International Conference on Medical image computing and computer-assisted intervention.* 234-241 (Springer).

61 He, K., Zhang, X., Ren, S. & Sun, J. in *Proceedings of the IEEE conference on computer vision and pattern recognition.* 770-778.

**SUPPORTING INFORMATION**

# Self-supervised Diffractive Representation Learning for Universal Pre-sensor Computing

*Jikai Gao,[1,2,#] Nanxing Chen,[1,2,3,4,#] Yuxiang Sun,[1,2] Shuo Wang,[1,2,4,*] Jingtian Hu,[1,2,5,*]*

[1]Ministry of Industry and Information Technology Key Lab of Micro-Nano Optoelectronic Information System, Harbin Institute of Technology (Shenzhen), Shenzhen 518055, Guangdong, P. R. China

[2]Guangdong Provincial Key Laboratory of Semiconductor Optoelectronic Materials and Intelligent Photonic Systems, Harbin Institute of Technology (Shenzhen), Shenzhen 518055, Guangdong, P. R. China

[3]National Key Laboratory of Laser Spatial Information, School of Astronautics, Harbin Institute of Technology, Harbin 150001, Heilongjiang, P. R. China

[4]Photonic Intelligence Ltd., Shenzhen 518055, Guangdong, P. R. China

[5]Key Laboratory of Photonic Technology for Integrated Sensing and Communication, Ministry of Education, Guangdong University of Technology, Guangzhou, 200124, Guangdong, China.

*Corresponding authors

hujingtian@hit.edu.cn, wangshuo@hit.edu.cn

#These authors contributed equally.

# Table of Contents for Supplementary Information

# 1. Self-supervised pre-training and downstream transfer

We pre-trained two diffractive encoders independently. OMAE-1 used the CIFAR-10 training set without class labels. OMAE-2 used the training split of the composite MedSegBench dataset without segmentation masks. In both cases, the complete grayscale image provided the reconstruction target.

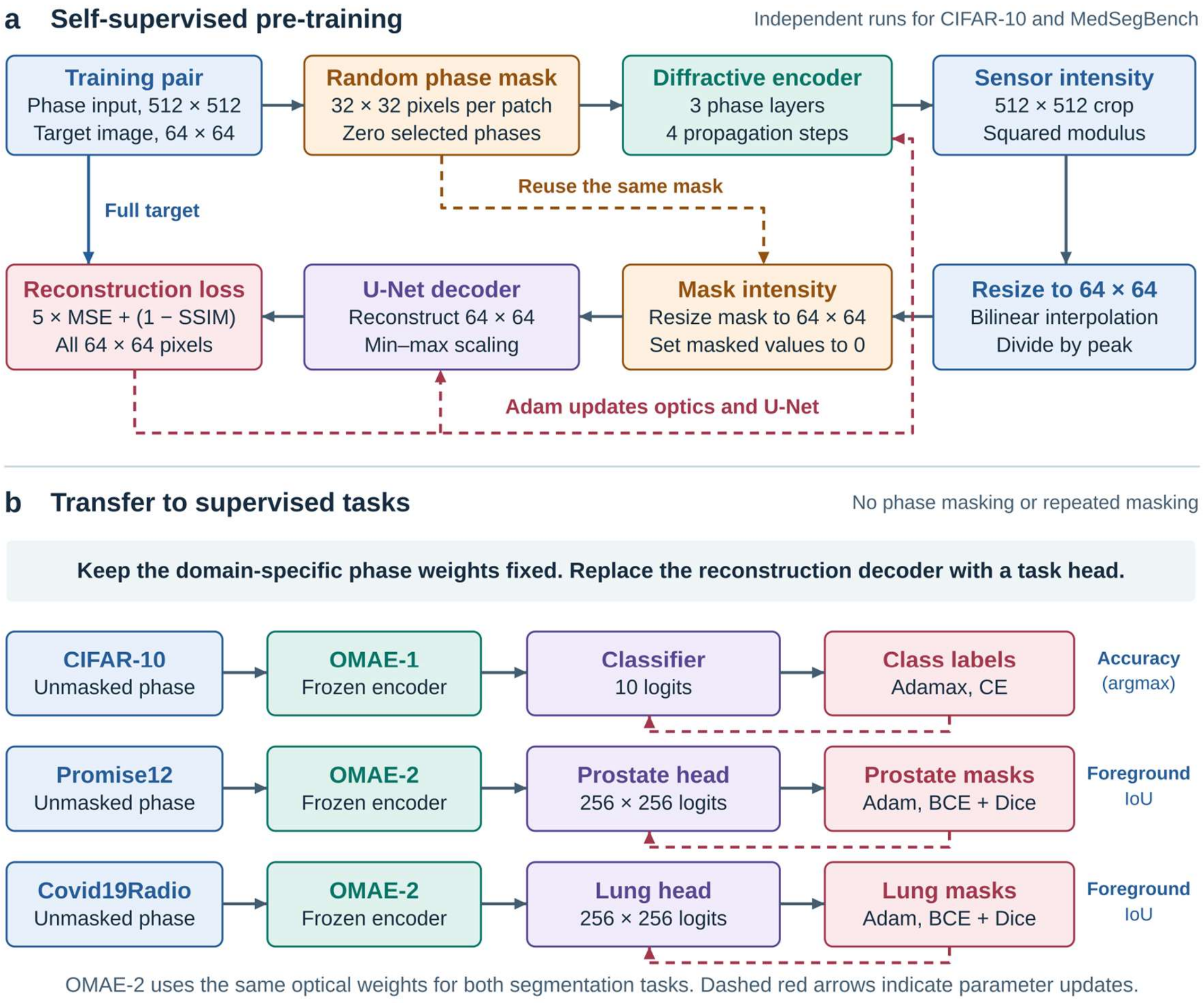

**Figure S1: Pre-training and transfer of the optical encoders.** (**a**) The same random pattern masked the input phase and the resized detector intensity. The full image provided supervision for joint optimization. (**b**) The pre-trained phase profiles were held fixed while each electronic head was optimized separately. Dashed red arrows identify the parameters updated by each loss. CE, cross-entropy. BCE, binary cross-entropy.

## Transfer of the optical weights

We saved the optical and electronic weights separately. For classification, we paired OMAE-1 with a ten-class classifier. For segmentation, we paired the same OMAE-2 weights with two independently trained heads for prostate delineation in Promise12MSBench and lung delineation in Covid19RadioMSBench. Both downstream networks received unmasked phase maps.

## Spatial correspondence between the two masks

Each $512 \times 512$ phase map was partitioned into a $16 \times 16$ grid of non-overlapping patches of $32 \times 32$ pixels. For each image and forward pass, we randomly permuted the 256 patch indices and selected the first 256 indices at masking ratio r. Ratios of 50% therefore masked 128 patches. We set the selected phase values to zero, which retained the incident amplitude at those positions.

After propagation, we resized the detector intensity to $64 \times 64$ by bilinear interpolation and divided it by its spatial maximum. We resized the binary mask to the same resolution and thresholded it at 0.5. Each selected patch then covered $4 \times 4$ detector samples. We zeroed these samples before reconstruction. The second mask preserved the patch coordinates even though diffraction redistributed the optical field across the detector.

## Reconstruction objective

For each sigmoid output $z$, we calculated the reconstruction as $(z - \min z)/(\max z - \min z + 10^{-8})$. We evaluated the mean squared error (MSE) and structural similarity index (SSIM, $11 \times 11$ window) against the full $64 \times 64$ reference image, including both visible and masked regions. The optical phase parameters and U-Net weights were updated jointly by backpropagation.

| Stage | Updated parameters | Optimizer | Objective |
| --- | --- | --- | --- |
| Pre-training | Encoder and U-Net | Adam | $5 \times \text{MSE} + (1 - \text{SSIM})$ |
| Classification | Classifier only | Adamax | Cross-entropy |
| Segmentation | One head per dataset | Adam | $0.4 \times \text{BCE} + 0.6 \times \text{Dice loss}$ |

**Table S1: Optimization by training stage** Both optimizers used $\beta_1 = 0.9$ and $\beta_2 = 0.999$. The segmentation objective used binary cross-entropy with logits and binary Dice loss, each evaluated from the raw output logits.

## Supervised adaptation

For each labeled mini-batch, we propagated the complete phase maps through the frozen encoder. The electronic head predicted either class logits or a spatial map of foreground logits. We computed the task loss from the labels or masks and backpropagated it to update only the electronic head. The classification run loaded a full hybrid checkpoint, whereas the segmentation runs loaded the optical encoder weights alone.

## Downstream evaluation

Classification accuracy was the fraction of validation images for which the largest logit corresponded to the correct label. For segmentation, we classified pixels with sigmoid probabilities above 0.5 as foreground and accumulated true-positive (TP), false-positive (FP) and false-negative (FN) pixel counts across batches within each dataset. Foreground intersection over union (IoU) was calculated as $\text{TP}/(\text{TP} + \text{FP} + \text{FN} + 10^{-8})$.

## 2. Architecture of the pre-training network

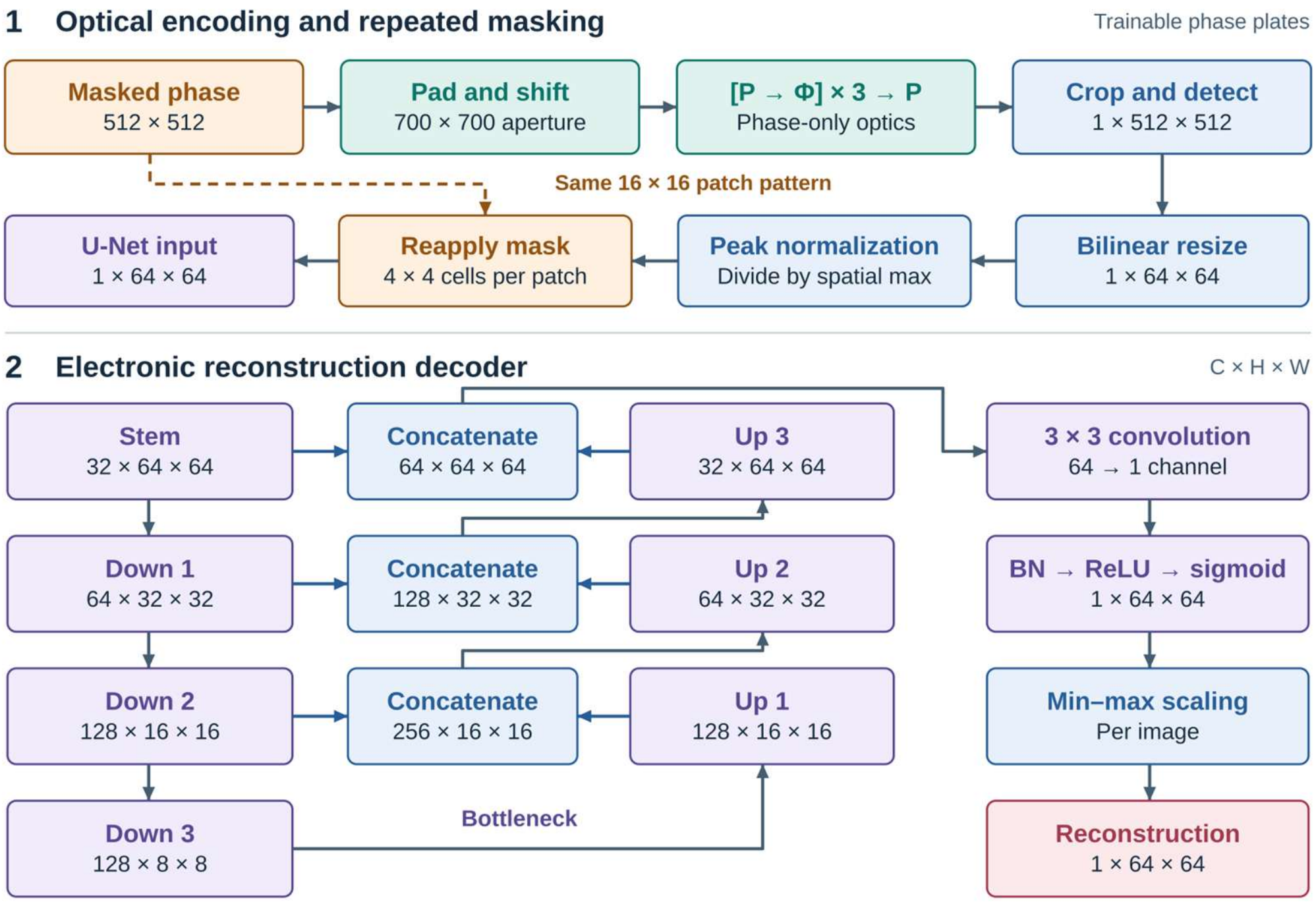

**Figure S2: Masked reconstruction network.** P denotes free-space propagation and $\Phi$ denotes phase modulation by one diffractive layer. Blue arrows in the U-Net indicate channel-wise skip concatenations. Tensor sizes are given as channels × height × width in Figures S2, S6 and S9.

### Diffractive encoder shared by all three architectures

We padded the phase map by 94 pixels on each side. Each of the three layers used an independent $350 \times 350$ array of real weights w. We mapped w to phase via $2\pi$ sigmoid(w) and replicated each value over a $2 \times 2$ area by nearest-neighbor interpolation. The resulting $700 \times 700$ phase profile multiplied the incident field by $\exp(i\varphi)$. Angular spectrum propagation preceded each modulation and followed the last layer. We took the squared magnitude of the central $512 \times 512$ field as the detector intensity.

### U-Net reconstruction decoder

A $3 \times 3$ convolution produced 32 channels. Each downsampling block used a $3 \times 3$ convolution followed by a stride-2 $4 \times 4$ convolution. Each upsampling block used a stride-2 $4 \times 4$ transposed convolution followed by a $3 \times 3$ convolution. The three skip concatenations yielded 256, 128 and 64 channels in decoding order. A final $3 \times 3$ convolution reduced the output to one channel before batch normalization (BN), ReLU and sigmoid activation.

The stem and downsampling path used leaky ReLU with a negative slope of 0.2. Upsampling blocks used ReLU. BN preceded these activations except in Down 3 and Up 1. The decoder used reflection padding for ordinary convolutions and no dropout.

## 3. Additional examples of masked image reconstruction

Nine image pairs were selected from each of four datasets. Each reconstruction was matched to the original grayscale image at the same position in the corresponding reference grid.

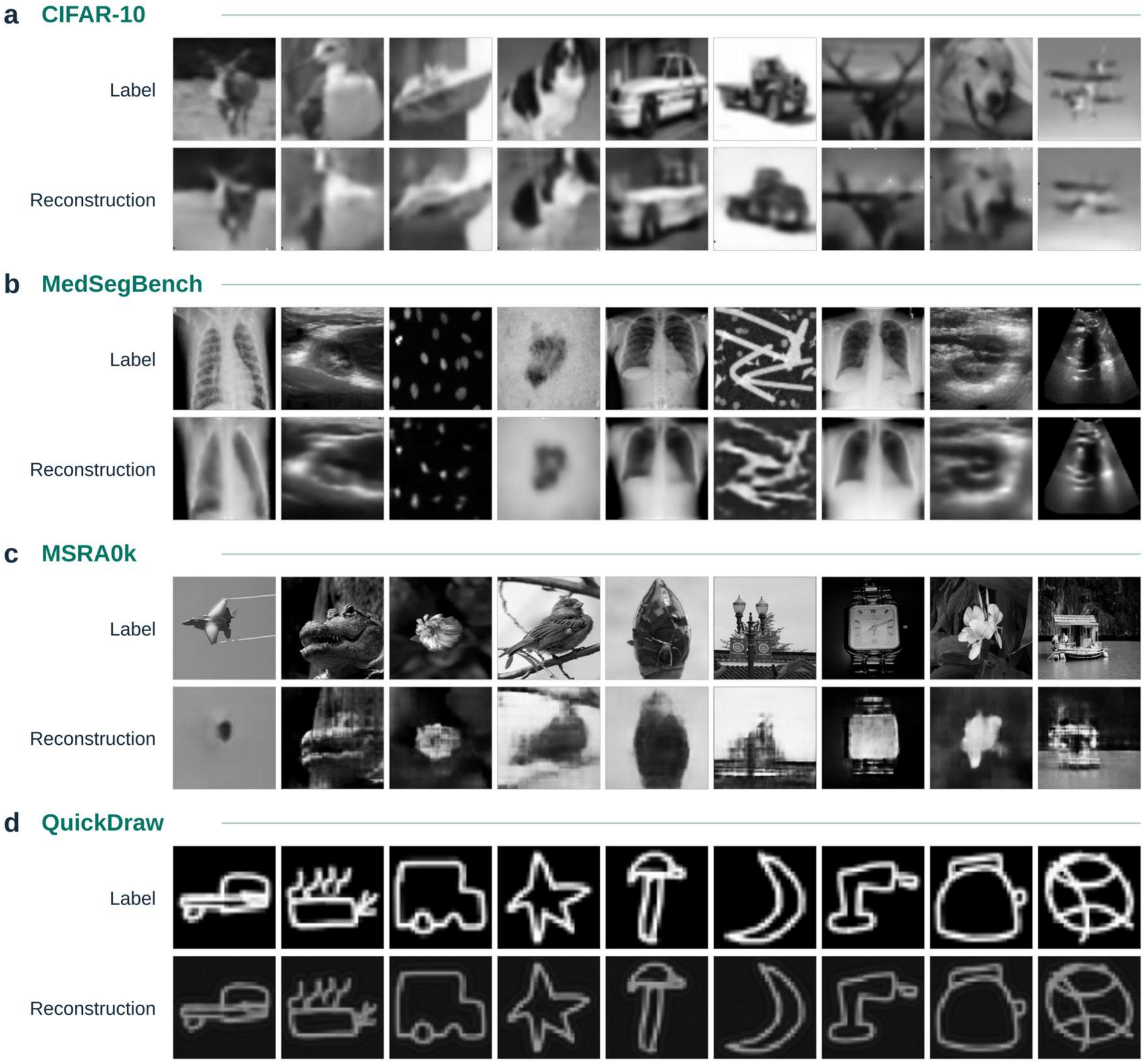

**Figure S3: Additional reconstruction examples** (**a**) CIFAR-10. (**b**) MedSegBench. (**c**) MSRA0k. (**d**) QuickDraw.

The reconstructions preserved the positions of major structures, such as the lung fields in chest radiographs and the outlines of QuickDraw sketches. Fine details were less distinct, particularly the clock face and the bird’s feathers in panel c.

## 4. Effect of masking ratio on optical feature extraction

We compared three diffractive encoders pre-trained on CIFAR-10 with masking ratios of 25%, 50% and 75%. We examined how the feature maps changed for a given input and whether the encoder that produced the most distinct maps across images also achieved the highest downstream classification accuracy.

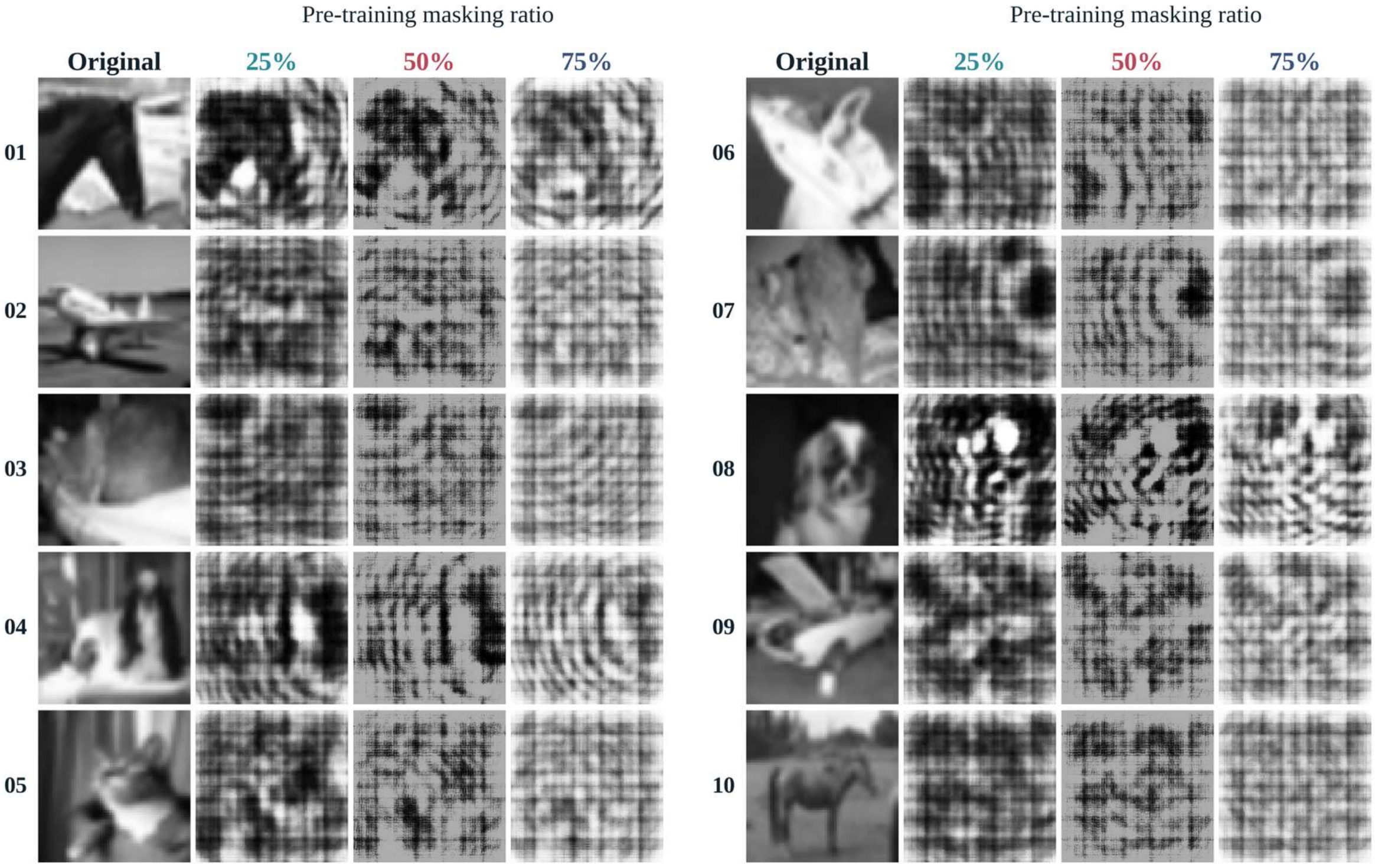

**Figure S4: Optical feature maps of matched images across masking ratios.** Each numbered row shows one original CIFAR-10 image and its optical feature maps for the three pre-training masking ratios. The two blocks show images 01–05 and 06–10, respectively. All maps are shown on the same 0–255 grayscale after removal of montage borders.

All three encoders produced a grid-like pattern whose local intensity varied with the input (**Figure S4**). For image 07, a dark region appeared near the right edge of the 25% and 50% maps and was less pronounced at 75%. Image 08 produced curved bands that distinguished it from image 09 at all three ratios. The relative differences depended on the image pair.

**Image matching.** The input phase and reference image montages were identical across groups. We matched all ten images by position, excluded the two empty tiles and removed four pixels from each edge of the $512 \times 512$ feature-map tiles to avoid the separators. This yielded 30 maps of $504 \times 504$ pixels.

**Pairwise comparison.** We quantified the spatial difference between two maps as one minus the Pearson correlation of their flattened pixel values. A larger distance indicates less similar spatial patterns. For images 08 and 09, the distance was greatest at 25% masking (0.856, 0.815 and 0.680 at 25%, 50% and 75%, respectively). For images 03 and 10, it was greatest at 50% (0.469, 0.544 and 0.259, respectively).

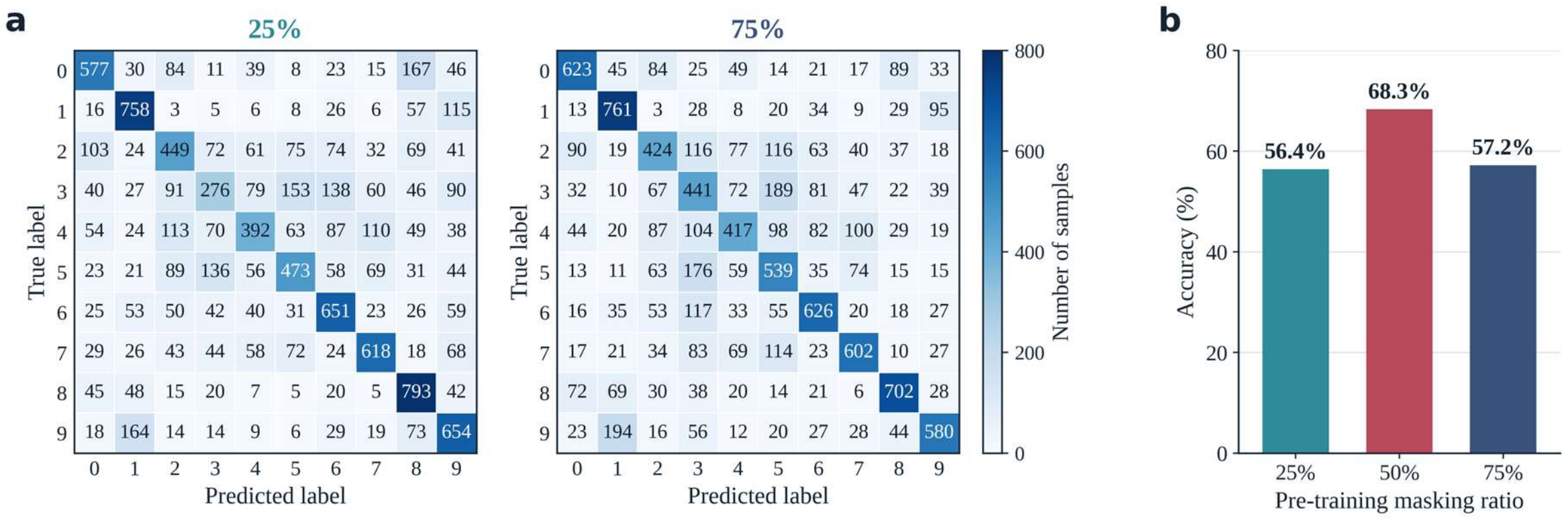

**Figure S5: Classification performance of diffractive optical encoders pre-trained with different masking ratios.** (**a**) Confusion matrices on the CIFAR-10 test set for hybrid models with optical encoders pre-trained at masking ratios of 25% and 75%. (**b**) Comparison of classification accuracies achieved with pre-training masking ratios of 25%, 50%, and 75%.

At pixel resolution, the 25% encoder produced the largest distance for 27 of 45 pairs and the 50% encoder for the other 18. Averaging over $8 \times 8$ blocks reversed their order by a small margin (0.627 at 50% vs. 0.622 at 25%). The 75% encoder yielded the smallest mean distance at every scale tested.

Classification accuracy peaked at 68.3% with 50% masking, exceeding the 25% and 75% results by 11.9 and 11.1 percentage points, respectively (**Figure S5b**). This supported the choice of 50% for classification. The ranking of image-pair distances depended on spatial scale, and these distances did not measure class separation.

We analyzed differently processed exports of ten validation images. In the 50% maps, 26.1% of pixels shared the maximum gray level of 173. The maps therefore support only a descriptive comparison. The 45 pairs shared images and were not independent.

## 5. Architecture of the hybrid classification network

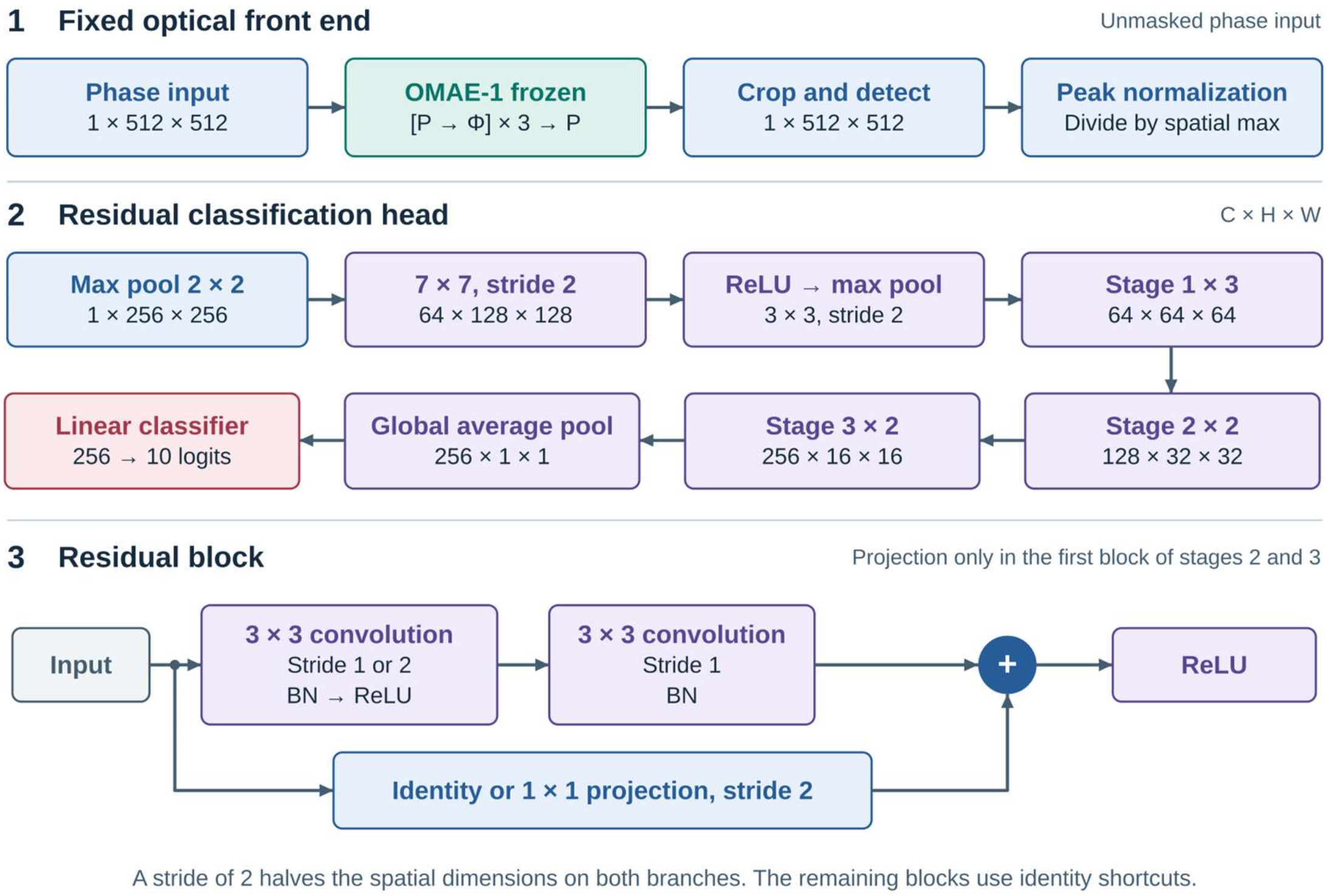

**Figure S6: CIFAR-10 classification network.** The frozen OMAE-1 encoder supplied a single intensity map to the classifier. The three stages contained seven residual blocks in total. The plus sign denotes element-wise addition.

### Intensity readout and residual stages

We divided each $512 \times 512$ intensity map by its maximum and applied $2 \times 2$ max pooling with stride 2. A $7 \times 7$ convolution with stride 2 and padding 3 mapped the result to 64 channels. ReLU and $3 \times 3$ max pooling with stride 2 and padding 1 produced a $64 \times 64$ feature grid. The stem contained no batch normalization.

Each residual block applied two $3 \times 3$ convolutions with padding 1 and BN. ReLU followed the first BN and the residual addition. In the first block of stages 2 and 3, the first convolution halved both spatial dimensions. A parallel $1 \times 1$ convolution with stride 2 matched the shortcut to the new shape. All other blocks used identity shortcuts.

### Classification readout

The final $256 \times 16 \times 16$ feature tensor was averaged over the spatial dimensions. A fully connected layer mapped the resulting 256-element vector to ten logits. During transfer, only the classifier received gradient updates.

## 6. Diffractive phase profiles after self-supervised and supervised training

We compared the three diffractive layers of OMAE-1 and OMAE-2 with those of three hybrid networks trained jointly for CIFAR-10 classification, prostate segmentation (PS12) or lung segmentation (COVD) (Figs. 2a, 3e and 4d). OMAE-1 was pre-trained on CIFAR-10 and OMAE-2 on a composite MedSegBench dataset. We examined whether the two encoders shared spatial patterns across image domains and whether their phase profiles were smoother than those of the task-specific encoders.

The two pre-trained encoders exhibited grid-like patterns across all three layers, whereas the supervised PS12 encoder showed concentric bands in layers 1 and 2 (**Figure S7a**). In the two pre-trained encoders, normalized total variation (TV) varied less across layers than that of the supervised encoders. The difference between the highest and lowest layer TV was 0.059 rad for OMAE-1 and 0.051 rad for OMAE-2, compared with 0.095–0.221 rad for the supervised encoders. However, both pre-trained encoders had higher mean TV than their respective controls (**Table S2a**).

| a Normalized TV (rad) | Layer 1 | Layer 2 | Layer 3 | Mean |
| --- | --- | --- | --- | --- |
| OMAE-1 | 0.648 | 0.590 | 0.635 | 0.624 |
| Supervised CIFAR-10 | 0.449 | 0.646 | 0.670 | 0.588 |
| OMAE-2 | 0.580 | 0.631 | 0.615 | 0.608 |
| Supervised PS12 | 0.588 | 0.631 | 0.525 | 0.581 |
| Supervised COVD | 0.463 | 0.558 | 0.489 | 0.503 |

| b Radial power overlap | Layer 1 | Layer 2 | Layer 3 | Mean |
| --- | --- | --- | --- | --- |
| OMAE-1 vs. OMAE-2 | 0.786 | 0.873 | 0.819 | 0.826 |
| OMAE-1 vs. supervised CIFAR-10 | 0.666 | 0.746 | 0.779 | 0.730 |
| OMAE-2 vs. supervised PS12 | 0.787 | 0.773 | 0.801 | 0.787 |
| OMAE-2 vs. supervised COVD | 0.788 | 0.849 | 0.812 | 0.816 |

**Table S2: Layer-wise phase variation and radial power spectrum overlap.**

Each comparison pairs layers at the same depth. Means were calculated before rounding. An overlap of 1 denotes identical fractions of power in all 32 radial bands.

The mean radial power overlap between OMAE-1 and OMAE-2 was 0.826 (**Table S2b**). This exceeded the overlap between OMAE-1 and the supervised CIFAR-10 encoder (0.730) but was close to that between OMAE-2 and the supervised COVD encoder (0.816). The pre-trained pair had greater overlap than the two CIFAR-10 encoders at every depth, with the largest difference in layer 2 (0.873 versus 0.746). The overlap alone cannot establish that these features caused the transfer performance reported in Figs. 3 and 4.

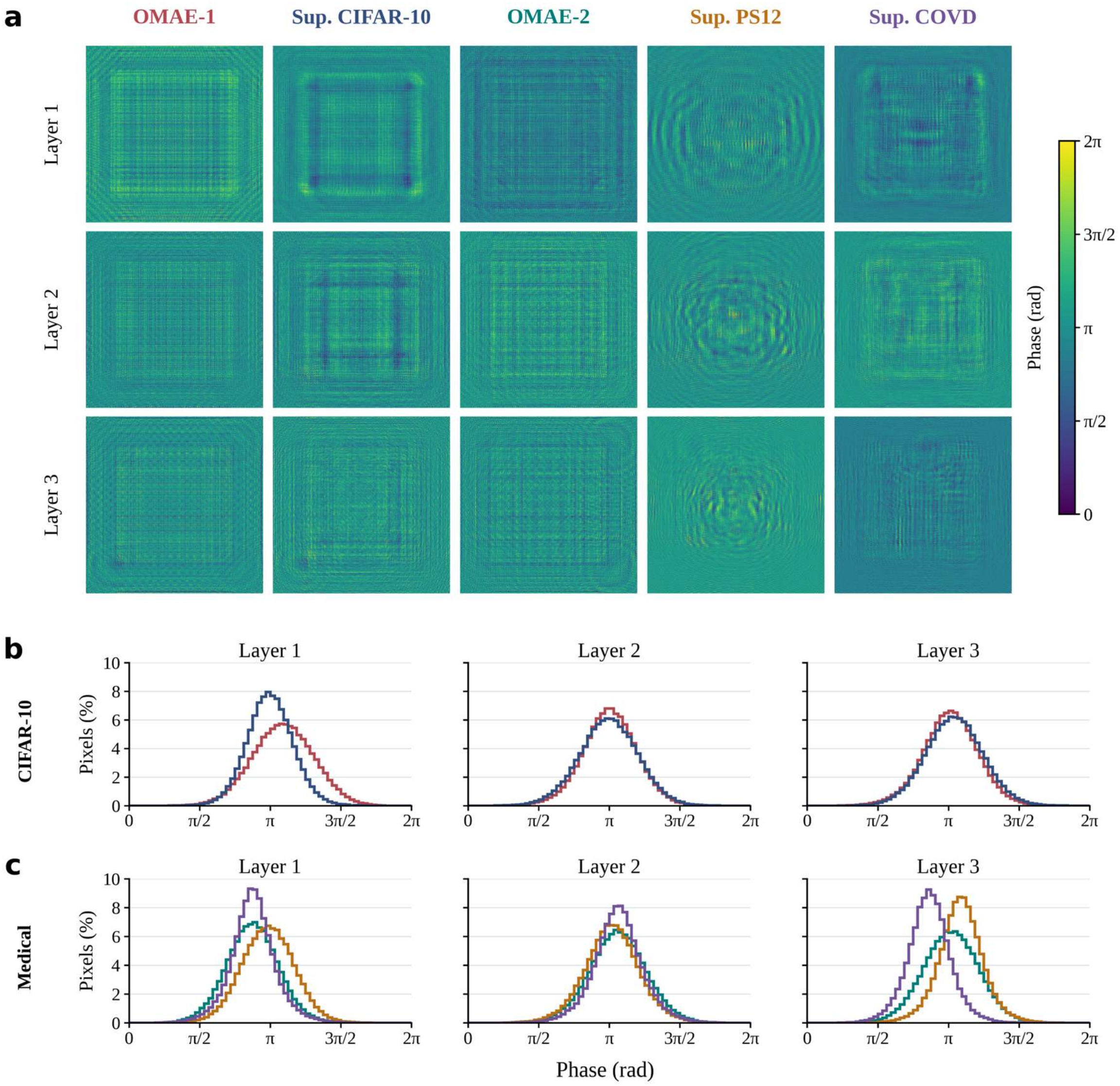

**Figure S7: Diffractive phase profiles and phase histograms.** (**a**) Phase profiles of the five encoders, arranged by layer. (**b**) CIFAR-10 and (**c**) medical image comparisons. Each histogram shows the percentage of samples in 64 equal bins spanning 0 to $2\pi$. Curve colors correspond to the column headings in (a). Sup. denotes supervised training.

In layer 1, 71.0% of OMAE-1 phase values fell between $3\pi/4$ and $5\pi/4$, compared with 87.8% for the supervised CIFAR-10 encoder (**Figure S7b**). This broader distribution coincided with higher TV in layer 1, whereas OMAE-1 had lower TV in layers 2 and 3. In layer 3, the OMAE-2 histogram peaked between the two supervised segmentation peaks (**Figure S7c**).

**Phase sampling and TV.** We recovered a $350 \times 350$ grid from each exported phase map by collapsing repeated rows and columns and mapping each color to the midpoint of its phase interval. The estimated TV was the mean of $|\arg(\exp(i\Delta\varphi))|$ over 244,300 horizontal and vertical neighbor pairs, where $\Delta\varphi$ denotes the phase difference. All values describe the displayed grid. The original $700 \times 700$ parameter arrays were unavailable.

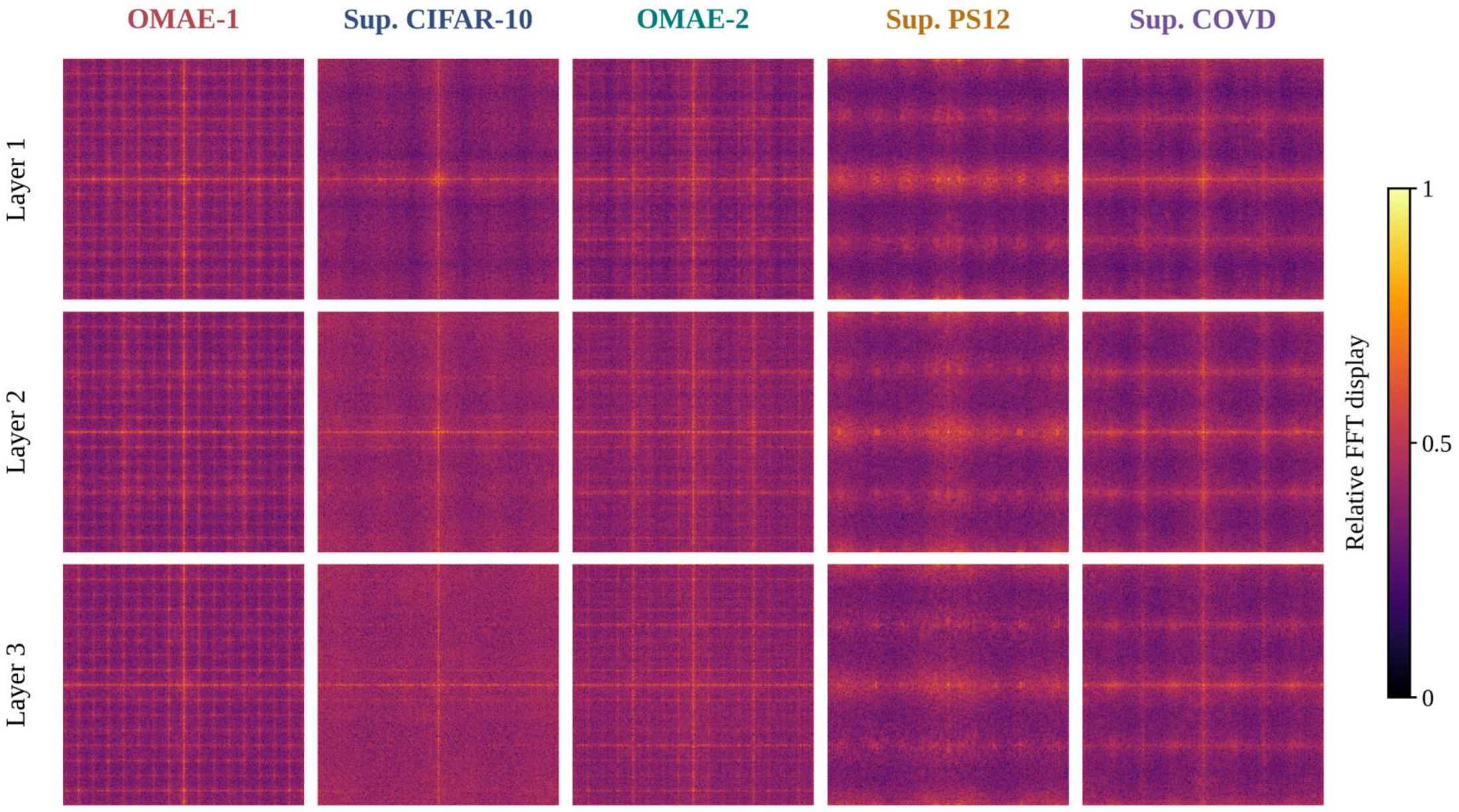

**Figure S8: Spatial frequency content of the diffractive layers.** Centered Fourier transforms of the complex modulation coefficients. The color scale gives the relative display level within each exported FFT image.

The two pre-trained encoders shared a grid of spectral peaks, most clearly visible in layer 2 (**Figure S8a**). In layer 1, the eight lowest radial bands accounted for 21.0% of the analyzed power in OMAE-1 and 41.6% in the supervised CIFAR-10 encoder. The corresponding fractions in layer 3 were 16.4% and 16.2%. For OMAE-2, these fractions remained between 17.3% and 18.0% across all three layers.

## 7. Architecture of the hybrid segmentation network

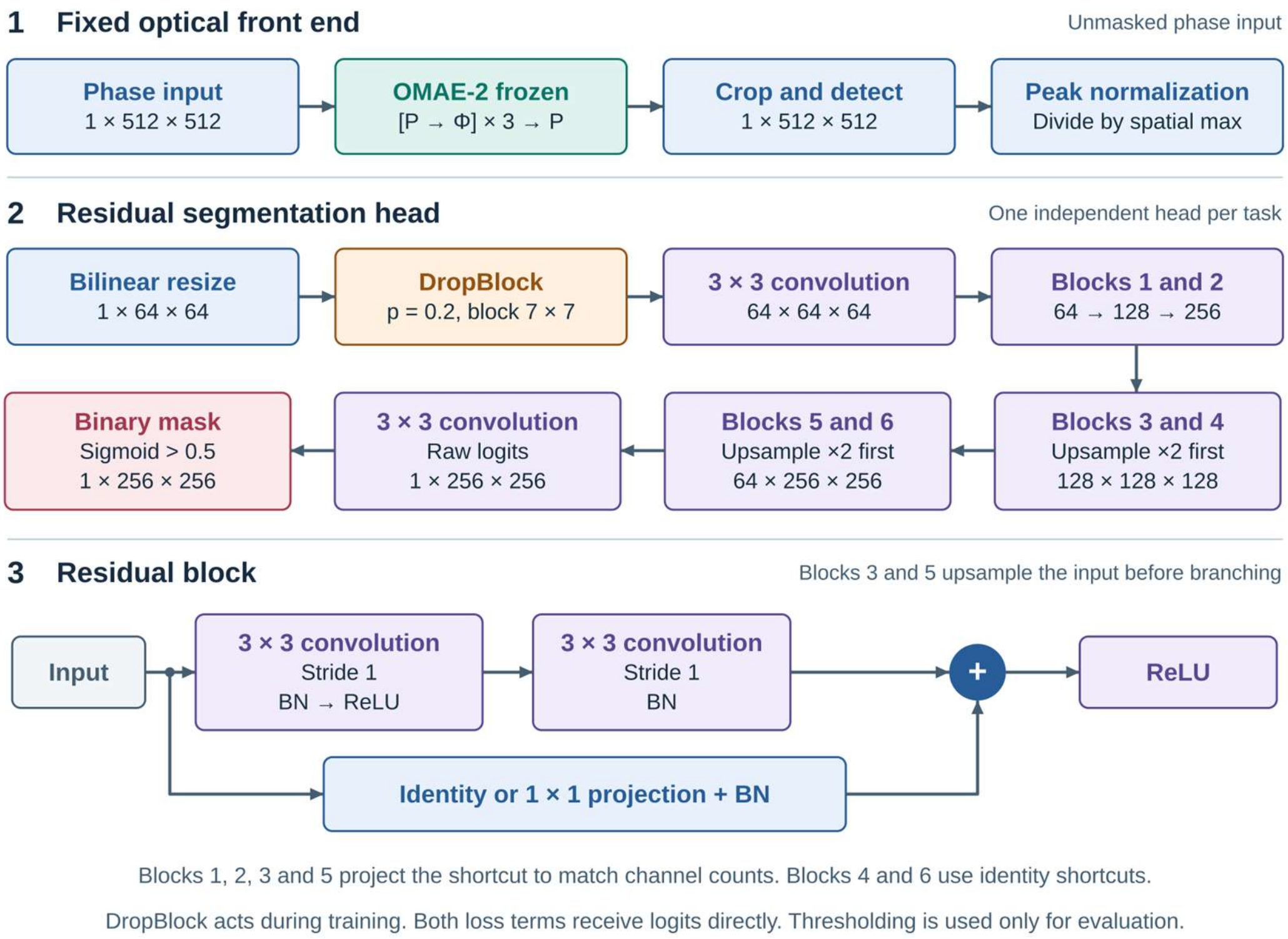

**Figure S9: Binary segmentation network.** OMAE-2 supplied features to a separate six-block head for each dataset. Upsampling preceded both branches in blocks 3 and 5. The binary mask was derived from the logits for evaluation.

### Feature regularization and spatial recovery

We normalized the $512 \times 512$ intensity map by its spatial maximum before bilinear downsampling to $64 \times 64$. In training mode, DropBlock suppressed contiguous regions with a block size of $7 \times 7$ and probability parameter $p = 0.2$. A $3 \times 3$ convolution then expanded the input to 64 channels.

Blocks 1 and 2 increased the channel count to 128 and 256 at $64 \times 64$. Blocks 3 and 5 first doubled the spatial dimensions by bilinear interpolation and then reduced the channel count to 128 and 64, respectively. Blocks 4 and 6 preserved their input shapes. All residual convolutions used stride 1.

### Residual projections and pixel-wise prediction

Each main branch applied a $3 \times 3$ convolution, BN, ReLU, a second $3 \times 3$ convolution and BN. Whenever the channel count changed, a $1 \times 1$ convolution followed by BN projected the shortcut. ReLU followed branch addition. The final $3 \times 3$ convolution produced one foreground logit per pixel on a $256 \times 256$ grid.

## Parameter counts for the three network architectures

| Module | Output channels or phase grid | Parameters |
| --- | --- | --- |
| Optical encoder | $3 \times (350 \times 350)$ | 367,500 |
| U-Net stem | 32 | 352 |
| Down 1, 2, 3 | 64 / 128 / 128 | 42,176 / 168,320 / 409,856 |
| Up 1, 2, 3 before concatenation | 128 / 64 / 32 | 409,856 / 299,264 / 74,880 |
| Reconstruction output | 1 | 578 |
| U-Net total | — | 1,405,282 |
| Classification stem | 64 | 3,200 |
| Stages 1, 2, 3 | 64 / 128 / 256 | 222,336 / 525,952 / 2,100,480 |
| Fully connected layer | 10 | 2,570 |
| Classifier total | — | 2,854,538 |
| Segmentation stem | 64 | 640 |
| Blocks 1, 2 | 128 / 256 | 230,144 / 919,040 |
| Blocks 3, 4 | 128 / 128 | 475,904 / 295,424 |
| Blocks 5, 6 | 64 / 64 | 119,168 / 73,984 |
| Segmentation output | 1 | 577 |
| Segmentation head total | — | 2,114,881 |

**Table S3: Parameters in the forward path**

Counts include convolutional and linear weights, biases where present and affine BN parameters. They exclude running statistics and unused modules. Slash-separated entries follow the order of the listed blocks.

## Independent parameters and trainable subsets

The three phase profiles contained 1,470,000 spatial samples controlled by 367,500 independent weights. Joint pre-training optimized 1,772,782 parameters per model. With the encoder frozen, the classification network updated 2,854,538 of 3,222,038 parameters. Each segmentation network updated 2,114,881 of 2,482,381 parameters.

## 8. Medical image classification by dataset of origin

The pre-trained diffractive encoder was evaluated by classifying images according to their MedSegBench subset of origin (**Table S4**). Neither segmentation masks nor diagnostic labels were used.

RGB channels were averaged to obtain grayscale images. Each nonconstant image was min–max normalized to [0, 1] and resized to $512 \times 512$ pixels by bilinear interpolation when necessary. The resulting images were phase-encoded. Training samples were shuffled and processed in batches of 16.

| ID | Source subset | Training | Validation | Test | Total |
| --- | --- | --- | --- | --- | --- |
| 0 | BBBC010 | 70 | 10 | 20 | 100 |
| 1 | Kvasir | 700 | 100 | 200 | 1,000 |
| 2 | ISIC2018 | 2,594 | 100 | 1,000 | 3,694 |
| 3 | DRIVE | 18 | 2 | 20 | 40 |
| 4 | CHASEDB1 | 19 | 2 | 7 | 28 |
| 5 | DCA1 | 93 | 13 | 28 | 134 |
| 6 | CHUAC | 21 | 3 | 6 | 30 |
| 7 | WBC | 280 | 40 | 80 | 400 |
| 8 | IDRiB | 47 | 6 | 27 | 80 |
| 9 | CellNuclei | 469 | 67 | 134 | 670 |
| | Total | 4,311 | 343 | 1,522 | 6,176 |

**Table S4: Class labels and MedSegBench splits (images)**

Counts follow the published MedSegBench splits [2].

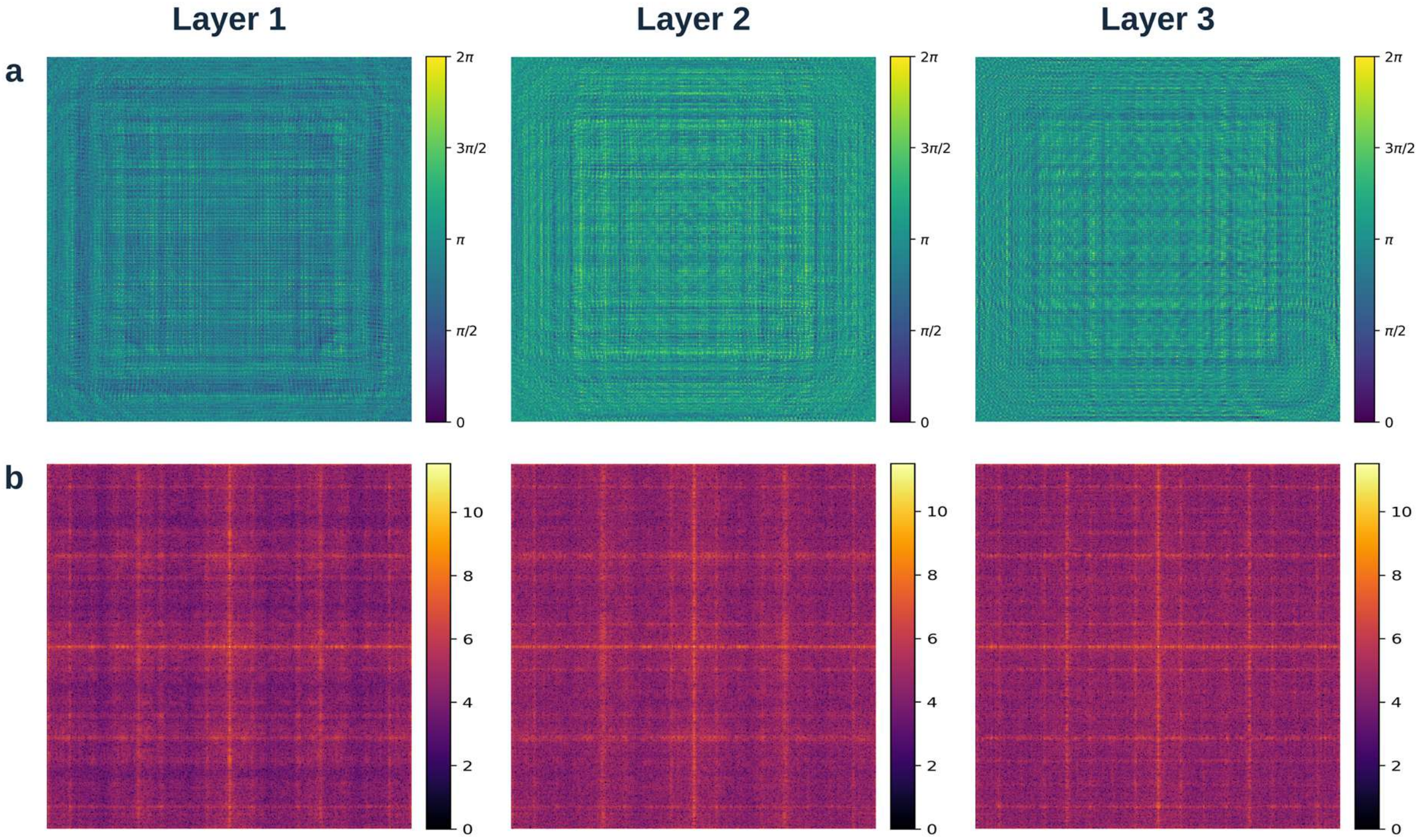

**Figure S10: Pre-trained optical encoder.** (**a**) Phase profiles of the three diffractive layers, displayed from 0 to $2\pi$. (**b**) Corresponding Fourier spectra of the complex transmission functions.

## Classification performance across the ten medical datasets

Validation accuracy increased from 73.76% to a peak of 96.79% (332/343), first reached at step 96, when validation loss was lowest (0.1155). At step 200, training and validation accuracies were 99.95% and 95.92%, respectively.

Recall varied across sources. The lowest recall was observed for CHUAC (0.33), with a further 0.33 of its images assigned to ISIC2018. ISIC2018 accounted for 60.2% of the training images. The mean recall of approximately 88.6% gave equal weight to all ten sources.

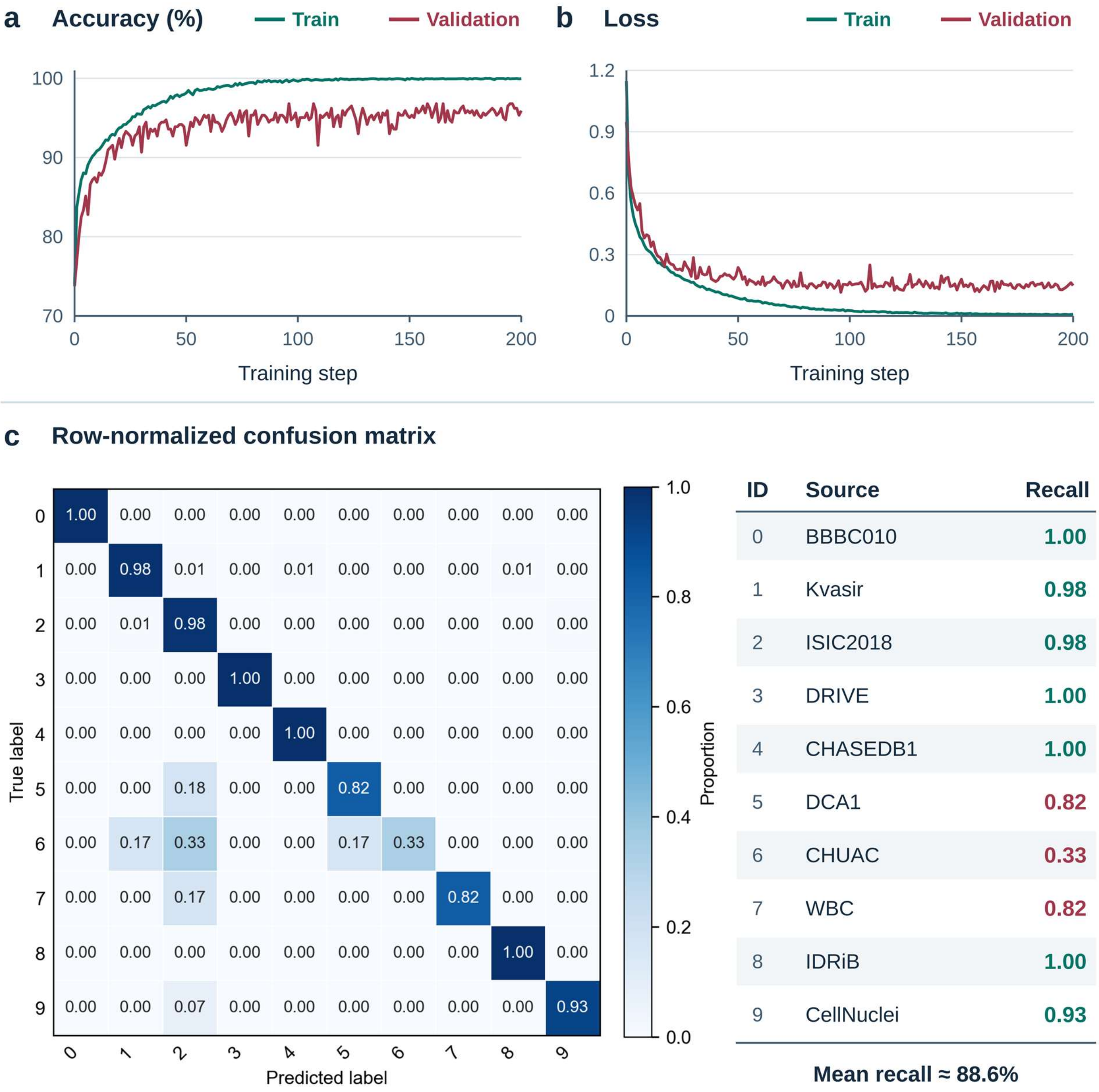

| | 0 | 1 | 2 | 3 | 4 | 5 | 6 | 7 | 8 | 9 |
|---|---|---|---|---|---|---|---|---|---|---|
| 0 | 1.00 | 0.00 | 0.00 | 0.00 | 0.00 | 0.00 | 0.00 | 0.00 | 0.00 | 0.00 |
| 1 | 0.00 | 0.98 | 0.01 | 0.00 | 0.01 | 0.00 | 0.00 | 0.00 | 0.01 | 0.00 |
| 2 | 0.00 | 0.01 | 0.98 | 0.00 | 0.00 | 0.00 | 0.00 | 0.00 | 0.00 | 0.00 |
| 3 | 0.00 | 0.00 | 0.00 | 1.00 | 0.00 | 0.00 | 0.00 | 0.00 | 0.00 | 0.00 |
| 4 | 0.00 | 0.00 | 0.00 | 0.00 | 1.00 | 0.00 | 0.00 | 0.00 | 0.00 | 0.00 |
| 5 | 0.00 | 0.00 | 0.18 | 0.00 | 0.00 | 0.82 | 0.00 | 0.00 | 0.00 | 0.00 |
| 6 | 0.00 | 0.17 | 0.33 | 0.00 | 0.00 | 0.17 | 0.33 | 0.00 | 0.00 | 0.00 |
| 7 | 0.00 | 0.00 | 0.17 | 0.00 | 0.00 | 0.00 | 0.00 | 0.82 | 0.00 | 0.00 |
| 8 | 0.00 | 0.00 | 0.00 | 0.00 | 0.00 | 0.00 | 0.00 | 0.00 | 1.00 | 0.00 |
| 9 | 0.00 | 0.00 | 0.07 | 0.00 | 0.00 | 0.00 | 0.00 | 0.00 | 0.00 | 0.93 |

| ID | Source | Recall |
|---|---|---|
| 0 | BBBC010 | **1.00** |
| 1 | Kvasir | **0.98** |
| 2 | ISIC2018 | **0.98** |
| 3 | DRIVE | **1.00** |
| 4 | CHASEDB1 | **1.00** |
| 5 | DCA1 | **0.82** |
| 6 | CHUAC | **0.33** |
| 7 | WBC | **0.82** |
| 8 | IDRiB | **1.00** |
| 9 | CellNuclei | **0.93** |

**Mean recall ≈ 88.6%**

**Figure S11: Medical image source classification.** (**a**) Training and validation accuracy. (**b**) Training and validation loss. (**c**) The confusion matrix was normalized by true class. The diagonal gives the recall of each source. The unweighted mean was calculated from the displayed two-decimal values.

## 9. Datasets, data splits and supervision

| Dataset | Training | Validation | Test | Total |
| --- | --- | --- | --- | --- |
| CIFAR-10 | 50,000 | — | 10,000 | 60,000 |
| Promise12MSBench | 1,031 | 147 | 295 | 1,473 |
| Covid19RadioMSBench | 14,814 | 2,115 | 4,236 | 21,165 |
| Two medical subsets combined | 15,845 | 2,262 | 4,531 | 22,638 |

**Table S5: Published dataset splits (images)**

CIFAR-10 has no separate official validation split. The MedSegBench counts refer to 2D images, with approximately 70%, 10% and 20% allocated to training, validation and testing, respectively.

CIFAR-10 contained 5,000 training images and 1,000 test images per class, with no separate official validation set. Both MedSegBench subsets followed an approximate 70% training, 10% validation and 20% test split (Table S5).

OMAE-1 was pre-trained on the CIFAR-10 training set. OMAE-2 was pre-trained on the training split of the composite MedSegBench dataset (MED). Grayscale images were resized to $512 \times 512$ pixels before phase encoding. The complete grayscale image at $64 \times 64$ pixels served as the reconstruction target, without class labels or segmentation masks (Figure S12a).

With the optical encoders fixed, the OMAE-1 classifier was trained on labeled CIFAR-10 images (Figure S12b). Separate OMAE-2 segmentation heads were trained on image–mask pairs from Promise12MSBench and Covid19RadioMSBench (Figure S12c) and evaluated on their respective test sets. The same training data were used for the control models.

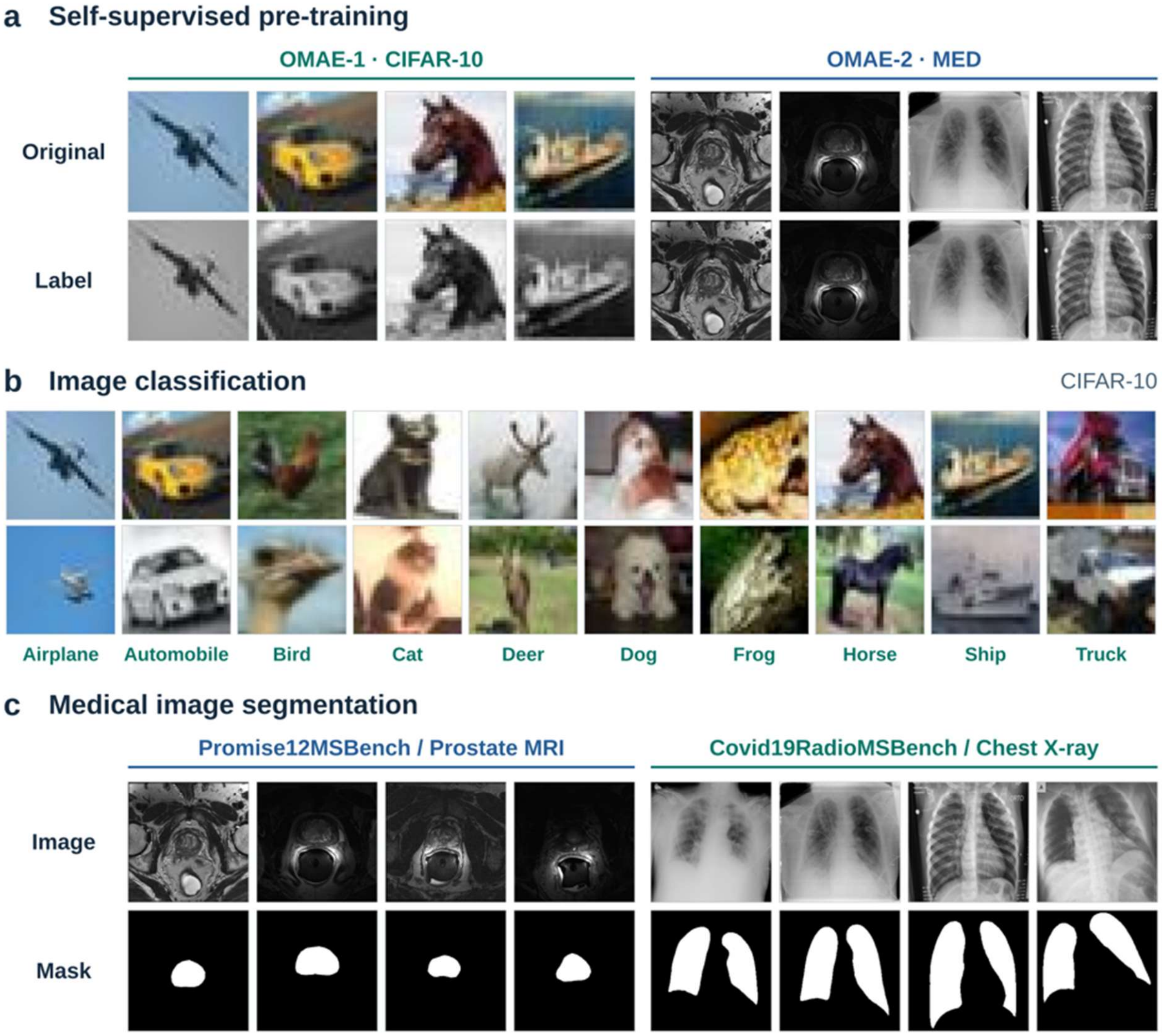

**Figure S12: Images and corresponding labels for pre-training and downstream tasks.** (**a**) Each original image is shown above its complete grayscale reconstruction target. (**b**) Two examples are shown for each of the ten CIFAR-10 classes. (**c**) Each medical image is shown above its ground-truth mask. White pixels indicate the prostate in axial MR images or the lungs in chest radiographs.